\newif\ifreview
\ifreview
\documentclass[prd,preprint,superscriptaddress,amsmath,amssymb,floatfix]{revtex4-2}
\else
\documentclass[prd,reprint,superscriptaddress,amsmath,amssymb,floatfix]{revtex4-2}
\fi

\usepackage{graphicx}
\usepackage{lineno}
\usepackage{color}
\usepackage{url}
\usepackage{bm}
\newcommand{\thickhline}{\noalign{\hrule height 1.2pt}}
\usepackage[colorlinks=true,linkcolor=blue,citecolor=blue,urlcolor=blue]{hyperref}

\begin{document}

\ifreview\linenumbers\fi

\title{Search for galactic $^{23}$Na axions via resonant absorption in the NEON NaI(Tl) detector}

\author{Seo Hyun Lee}
\affiliation{IBS School, University of Science and Technology (UST), Daejeon 34113, Republic of Korea}
\affiliation{Center for Underground Physics, Institute for Basic Science (IBS), Daejeon 34126, Republic of Korea}
\author{Sungjin Cho}
\affiliation{Center for Underground Physics, Institute for Basic Science (IBS), Daejeon 34126, Republic of Korea}
\author{Eunju Jeon}
\affiliation{Center for Underground Physics, Institute for Basic Science (IBS), Daejeon 34126, Republic of Korea}
\affiliation{IBS School, University of Science and Technology (UST), Daejeon 34113, Republic of Korea}
\author{Jinyu Kim}
\affiliation{HANARO Utilization Division, Korea Atomic Energy Research Institute (KAERI), Daejeon 34057, Republic of Korea}
\author{Kyungwon Kim}
\affiliation{Center for Underground Physics, Institute for Basic Science (IBS), Daejeon 34126, Republic of Korea}
\author{Sung Hyun Kim}
\affiliation{Center for Underground Physics, Institute for Basic Science (IBS), Daejeon 34126, Republic of Korea}
\author{Sun Kee Kim}
\affiliation{Department of Physics and Astronomy, Seoul National University, Seoul 08826, Republic of Korea}
\author{Yeongduk Kim}
\affiliation{Center for Underground Physics, Institute for Basic Science (IBS), Daejeon 34126, Republic of Korea}
\affiliation{IBS School, University of Science and Technology (UST), Daejeon 34113, Republic of Korea}
\author{Young Ju Ko}
\affiliation{Department of Physics, Jeju National University, Jeju 63243, Republic of Korea}
\author{Byoung-Cheol Koh}
\affiliation{Department of Physics, Chung-Ang University, Seoul 06973, Republic of Korea}
\author{Chang Hyon Ha}
\affiliation{Department of Physics, Chung-Ang University, Seoul 06973, Republic of Korea}
\author{In Soo Lee}
\affiliation{Center for Underground Physics, Institute for Basic Science (IBS), Daejeon 34126, Republic of Korea}
\author{Hyun Su Lee}
\email{hyunsulee@ibs.re.kr}
\affiliation{Center for Underground Physics, Institute for Basic Science (IBS), Daejeon 34126, Republic of Korea}
\affiliation{IBS School, University of Science and Technology (UST), Daejeon 34113, Republic of Korea}
\author{Jaison Lee}
\affiliation{Center for Underground Physics, Institute for Basic Science (IBS), Daejeon 34126, Republic of Korea}
\author{Yoomin Oh}
\affiliation{Center for Underground Physics, Institute for Basic Science (IBS), Daejeon 34126, Republic of Korea}
\author{Kihong Park}
\affiliation{Center for Underground Physics, Institute for Basic Science (IBS), Daejeon 34126, Republic of Korea}
\author{H\'{e}lo\"{i}se Pimbert}
\affiliation{Department of Physics, Jeju National University, Jeju 63243, Republic of Korea}
\author{Gyun Ho Yu}
\affiliation{Center for Underground Physics, Institute for Basic Science (IBS), Daejeon 34126, Republic of Korea}
\collaboration{NEON Collaboration}
\author{Kyu Jung Bae}
\affiliation{Department of Physics, Kyungpook National University, Daegu 41566, Republic of Korea} 
\author{Sedong Shin}
\affiliation{Laboratory of Symmetry and Structure of the Universe, Department of Physics, Jeonbuk National University, Jeonju 54896, Republic of Korea}
\affiliation{School of Physics, Korea Institute for Advanced Study, Seoul 02455, Republic of Korea}
\affiliation{Particle Theory and Cosmology Group, Center for Theoretical Physics of the Universe, Institute for Basic Science, Daejeon 34126, Republic of Korea}
\author{Seokhoon Yun}
\affiliation{Department of Physics, Kyungpook National University, Daegu 41566, Republic of Korea}
\affiliation{Particle Theory and Cosmology Group, Center for Theoretical Physics of the Universe, Institute for Basic Science, Daejeon 34126, Republic of Korea}

\begin{abstract}
Axions with couplings to nucleons too large to be excluded by the SN1987A cooling bound remain poorly constrained by direct searches. Massive carbon-burning stars in the Milky Way have recently been identified as a continuous source of monoenergetic 440~keV axions emitted by thermally excited $^{23}$Na. Owing to the unpaired proton of $^{23}$Na, these axions predominantly probe the axion-proton coupling. We present the details of the first direct search for these galactic axions through their resonant absorption, reported in a companion Letter, using the NaI(Tl) crystals of the NEON experiment as both the target and the detector of the 440~keV de-excitation $\gamma$ ray. With an exposure of 11\,494~kg$\cdot$days, no excess is observed, and the axion absorption rate is constrained to be below 0.87~counts/kg/day at 90\% credible level (CL). Including the statistical distribution of the galactic flux and stellar reabsorption, we exclude effective axion-nucleon couplings in the range $2.26 \times 10^{-6} < |g_{\text{eff}}^{^{23}\text{Na}, aNN}| < 1.26 \times 10^{-2}$ at 90\% CL. This range lies in the regime in which axions are trapped in a core-collapse supernova core, where the existing constraints rely mainly on SN1987A and are under debate, whereas the present bound is independent of supernova modeling. For QCD axions, this excludes KSVZ axions with masses $29~\text{eV} \lesssim m_a \lesssim 1.3$~keV, a lower mass bound 9 and 13 times more stringent than those of the solar $^{57}$Fe and $^{83}$Kr searches (95\% CL), respectively, and about 190 times more stringent than that of solar $^7$Li searches, when all are evaluated with the same, modern QCD axion couplings. For KSVZ and DFSZ axions, unlike the neutron-dominated $^{57}$Fe and $^{83}$Kr bounds, it is free from cancellations in the nucleon couplings. These results establish NaI(Tl) dark matter detectors as sensitive probes of axion-nucleon couplings.
\end{abstract}

\maketitle

\section{Introduction}
\label{sec:intro}
The axion is the pseudoscalar particle predicted by the Peccei-Quinn solution of the strong CP problem of quantum chromodynamics~\cite{Peccei:1977hh,Weinberg:1977ma,Wilczek:1977pj}. Experimental searches have concentrated on light axions and their coupling to photons~\cite{Sikivie:1983ip,ADMX:2018gho,ADMX:2019uok,ADMX:2021nhd,CAPP:2020utb,Yi:2022fmn,CAPP:2024dtx,HAYSTAC:2020kwv,CAST:2017uph}. Much less is known experimentally about QCD axions with masses of electronvolts and above, as in the KSVZ~\cite{Kim1979,Shifman1980} and DFSZ~\cite{Dine1981,Zhitnitsky1980} models, for which the coupling to nucleons offers an alternative handle. Astrophysical arguments exclude most of this region, with one notable exception known as the ``Turner window''~\cite{Turner1990}. The duration of the SN1987A neutrino burst limits the energy that axions can carry away from the supernova core~\cite{SN1987A,Raffelt:2006cw,Caputo:2024oqc}, but hadronic (KSVZ-type) axions heavier than about 1~eV couple to nucleons so strongly that they are trapped in the core, and the cooling argument no longer applies. In this window, the available constraints are the absence of axion-induced events in Kamiokande-II at the time of SN1987A, extensions of the cooling bound to larger couplings, and, for still larger couplings, the production of neutrons by solar axions in the Sudbury Neutrino Observatory (SNO)~\cite{Bhusal2021,Haxton_Na23_Arxiv2}. How far the SN1987A constraints reach depends on the conditions in the supernova core and the overlying stellar material and is a matter of current debate~\cite{Lella2024,Haxton_Na23_Arxiv2}, which motivates a laboratory test that does not involve supernova physics.

The coupling of the axion to nucleons is described by the interaction Lagrangian~\cite{Haxton_Na23_Arxiv2}
\begin{equation}
\begin{split}
\mathcal{L}_{aNN} &= \frac{1}{2m_N}\,\bar{N}\gamma^\mu\gamma_5\left(g^0_{aNN} + g^3_{aNN}\tau_3\right)N\,\partial_\mu a \\
&= \frac{1}{2m_N}\,\bar{N}\gamma^\mu\gamma_5\left[g_{app}\frac{1+\tau_3}{2} + g_{ann}\frac{1-\tau_3}{2}\right]N\,\partial_\mu a ,
\end{split}
\label{eq:lagrangian}
\end{equation}
where $N = (p, n)^T$ is the nucleon doublet, $m_N$ is the nucleon mass, $\tau_3$ is the third isospin Pauli matrix, and the dimensionless axion-proton and axion-neutron couplings, $g_{app}$ and $g_{ann}$, are related to the isoscalar and isovector couplings by $g^0_{aNN} = (g_{app} + g_{ann})/2$ and $g^3_{aNN} = (g_{app} - g_{ann})/2$. In hadronic axion models such as the KSVZ model, in which these couplings are induced by the axion-gluon coupling, the proton coupling dominates, while the neutron coupling is compatible with zero~\cite{GrilliDiCortona2016}.

Historically, stellar axion searches have focused on the 14.4~keV M1 transition of primordial $^{57}$Fe in the Sun~\cite{Haxton1991,Moriyama1995}, searched for through resonant absorption in laboratory $^{57}$Fe targets~\cite{Krcmar1998,Namba2007,Derbin2009,Derbin2011}, through axion-photon conversion in the CAST magnet~\cite{CAST2009Fe57}, and through the axio-electric effect~\cite{CUORE2013Fe57,XENON1T2020ER}. The most sensitive of the resonant-absorption searches obtained $m_a \le 145$~eV (95\% CL) for the hadronic axion~\cite{Derbin2011}. A similar search with the 9.4~keV M1 transition of $^{83}$Kr obtained $m_a \le 100$~eV~\cite{Gavrilyuk2015Kr}. Since the valence nucleon of both $^{57}$Fe and $^{83}$Kr is a neutron, these searches are only weakly sensitive to the proton-dominated couplings of hadronic axion models, and their effective couplings can even vanish within the current uncertainties of the QCD axion parameters~\cite{Derbin2009,GrilliDiCortona2016}. Solar axions emitted in the 477.6~keV M1 transition of $^7$Li, populated by $^7$Be electron capture in the pp chain, have also been searched for through resonant absorption~\cite{Krcmar2001,Belli2012Li7,AMoRE2026} and other channels~\cite{Bellini2008}, with the most stringent limit, $m_a < 6.7$~keV (90\% CL), recently obtained by AMoRE-I~\cite{AMoRE2026}.

A new source of nucleon-coupled axions was recently identified by Haxton \textit{et al.}: the massive stars of the Milky Way in their carbon-burning phase, which continuously emit monoenergetic 440~keV axions~\cite{Haxton_Na23_PRL2025,Haxton_Na23_Arxiv1,Haxton_Na23_Arxiv2}. These stars synthesize large amounts of $^{23}$Na and keep it at temperatures of $\sim 10^9$~K, at which its 440~keV first excited state is thermally populated and repeatedly de-excites by axion emission. Because of its unpaired proton, $^{23}$Na is predominantly sensitive to the axion-proton coupling, $g_{\text{eff}}^{^{23}\text{Na}, aNN} \approx g_{app} - 0.062\, g_{ann}$, complementing the $^{57}$Fe and $^{83}$Kr searches. Its M1 transition strength is, moreover, nearly 30 times larger than that of $^{57}$Fe. Light axions of this kind may be observed indirectly as 440~keV $\gamma$ rays produced by axion-photon conversion in the galactic magnetic field, a signature accessible to all-sky $\gamma$-ray telescopes but dependent on the axion-photon coupling and the axion mass~\cite{Haxton_Na23_PRL2025}. Alternatively, the galactic axions can be detected directly through their resonant absorption by $^{23}$Na in NaI(Tl) crystals, in which case production, propagation, and detection are governed by the axion-nucleon coupling alone. Haxton \textit{et al.} estimated that existing NaI(Tl) arrays could probe couplings of $10^{-6}$--$10^{-2}$ with an exposure of 500~kg$\cdot$yr~\cite{Haxton_Na23_Arxiv1,Haxton_Na23_Arxiv2}, but such a search had not been carried out with experimental data. We have performed it with the NaI(Tl) array of the NEON (Neutrino Elastic-scattering Observation with NaI) experiment~\cite{NEON:2022hbk,NEON:2024Upgrade}.

The main results of this search are reported in a companion Letter~\cite{NEON_Na23_PRL}. It is the first direct search for the galactic $^{23}$Na axions and probes the Turner window with a laboratory measurement, independently of supernova modeling. In this paper, we describe the analysis in detail, including the background model, the systematic uncertainties, the cross-checks of the signal extraction, and the tests for neutron-induced backgrounds, and we compare the results with other laboratory searches and astrophysical constraints on a common basis. Section~\ref{sec:theory} summarizes the production of the axions in carbon-burning stars, their flux at Earth, and their resonant absorption in NaI(Tl). The NEON experiment and the data set are described in Sec.~\ref{sec:neon}, and the signal search, including the detection efficiency, the likelihood fit, the systematic uncertainties, and potential neutron-induced backgrounds, in Sec.~\ref{sec:search}. The resulting limits on the signal rate, the effective axion-nucleon coupling, and the mass of QCD axions are presented in Sec.~\ref{sec:results} and compared with other laboratory searches and astrophysical constraints in Sec.~\ref{sec:comparison}. We conclude in Sec.~\ref{sec:discussion}.

\section{Galactic $^{23}$Na axions and their resonant detection}
\label{sec:theory}
We follow the framework developed in Refs.~\cite{Haxton_Na23_PRL2025,Haxton_Na23_Arxiv1,Haxton_Na23_Arxiv2}. Unless stated otherwise, the theoretical inputs used in this work are taken from these references, in particular from the detailed treatment in Ref.~\cite{Haxton_Na23_Arxiv2}.

$^{23}$Na has been identified as the dominant source of continuous galactic line axions at high stellar core temperatures~\cite{Haxton_Na23_PRL2025}. During the late-stage carbon-burning phase of stars with masses $M \gtrsim 7.5 M_\odot$, where $M_\odot$ is the solar mass~\cite{Woosley2002}, substantial quantities of $^{23}$Na (approximately $0.1 M_\odot$ per star) are synthesized \textit{in situ}~\cite{Haxton_Na23_PRL2025}. These stars are the progenitors of core-collapse and electron-capture supernovae and, at the lower end of this mass range, of ONeMg white dwarfs, i.e., white dwarfs composed mainly of oxygen, neon, and magnesium, the ashes of carbon burning~\cite{Nomoto1984,Woosley2002,Doherty2015}.

At the core temperatures of these carbon-burning stars, $T \sim 10^9$~K, the 440~keV first excited state ($5/2^+$) of $^{23}$Na is thermally populated, with a Boltzmann occupation of about 1\% at $T = 10^9$~K~\cite{Haxton_Na23_Arxiv2}. Because the excited state is continuously repopulated by thermal excitation and de-excites in part by axion emission, the $^{23}$Na nuclei act as thermal ``axion pumps'' that continuously emit 440~keV axions~\cite{Haxton_Na23_PRL2025}. Carbon burning lasts up to tens of thousands of years, and several hundred such stars are burning carbon in the Milky Way at any given time, so that their combined emission yields a continuous flux of monoenergetic 440~keV axions at Earth~\cite{Haxton_Na23_PRL2025,Haxton_Na23_Arxiv2}.

When these galactic axions traverse terrestrial detectors, they can be detected via resonant absorption~\cite{Haxton_Na23_Arxiv2,Haxton_Na23_PRL2025}. The NaI(Tl) crystal is well suited for this purpose: since natural sodium consists of 100\% $^{23}$Na, the crystal serves simultaneously as a dense target and an efficient $\gamma$-ray detector. The incoming 440~keV axion is resonantly absorbed by a $^{23}$Na nucleus in the detector, exciting it to the 440~keV level, and the nucleus subsequently de-excites by emitting a distinctive 440~keV $\gamma$ ray that can be fully absorbed in the crystal.

Both the emission and the absorption of the axion are governed by its coupling to nucleons, Eq.~(\ref{eq:lagrangian}). For the 440~keV M1 transition of $^{23}$Na, the couplings enter only through the effective coupling
\begin{equation}
g_{\text{eff}}^{^{23}\text{Na}, aNN} = \frac{2\,(\beta_s\,g^0_{aNN} + g^3_{aNN})}{1+\beta_s} \simeq g_{app} - 0.062\,g_{ann} ,
\label{eq:geff}
\end{equation}
where $\beta_s = 0.884$ is the shell-model ratio of the isoscalar to isovector spin matrix elements of the transition~\cite{Haxton_Na23_Arxiv2,Haxton1991}. The small weight of $g_{ann}$ reflects the unpaired proton of $^{23}$Na.

Because the flux at Earth is the combined emission of a limited number of stars at different distances and evolutionary stages, it is a statistical quantity. Based on Monte Carlo simulations of the spatial and evolutionary distributions of these progenitors, the median flux, $\langle \phi_a^{\text{galactic}} \rangle$, can be expressed as a function of the effective coupling as~\cite{Haxton_Na23_PRL2025,Haxton_Na23_Arxiv2}
\begin{equation}
\langle \phi_a^{\text{galactic}} \rangle = 0.214 \times 10^6 \left| \frac{g_{\text{eff}}^{^{23}\text{Na}, aNN}}{10^{-7}} \right|^2 \text{ cm}^{-2}\text{s}^{-1}.
\label{eq:fluxmedian}
\end{equation}
This expression is valid in the optically thin regime, $|g_{\text{eff}}^{^{23}\text{Na}, aNN}| < 10^{-5}$; at larger couplings, resonant reabsorption suppresses the escaping axion flux.
More precisely, the flux follows a probability distribution that is accurately described by a split Gaussian/Lorentzian form~\cite{Haxton_Na23_Arxiv2},
\begin{equation}
P[\phi] = \frac{\sqrt{2/\pi}}{\sigma_1 + \sigma_2}
\begin{cases}
e^{-(\phi - \phi_0)^2/2\sigma_1^2}, & \phi < \phi_0 \\
\left[ 1 + \pi (\phi - \phi_0)^2 / 2\sigma_2^2 \right]^{-1}, & \phi > \phi_0
\end{cases}
\label{eq:fluxpdf}
\end{equation}
with $\sigma_1 = 0.151\,\phi_0$, $\sigma_2 = 0.492\,\phi_0$, and the most probable flux
\begin{equation}
\phi_0 = 0.173 \times 10^6 \left| \frac{g_{\text{eff}}^{^{23}\text{Na}, aNN}}{10^{-7}} \right|^2 \text{ cm}^{-2}\text{s}^{-1}.
\end{equation}
The distribution has a long tail toward larger fluxes, reflecting the possibility of a nearby carbon-burning star, so that its median, Eq.~(\ref{eq:fluxmedian}), lies above $\phi_0$. The median flux is used to evaluate the expected event rate below, while the full distribution is used in Sec.~\ref{sec:coupling} to account for the uncertainty of the galactic flux in the coupling limit.

For axions reaching the detector, the interaction probability is governed by the resonant absorption cross section averaged over the thermally broadened axion line. The 3/2$^+$ (g.s.) $\to$ 5/2$^+$ (440~keV) transition can be treated in the allowed (Gamow-Teller) limit, and the nuclear matrix element can be normalized to the measured radiative width of the excited state, $\Gamma_\gamma$~\cite{Basunia:2021nds23}, which reduces the dependence on nuclear models. The flux-averaged cross section is then~\cite{Haxton_Na23_Arxiv2}
\begin{equation}
\begin{split}
\langle \sigma \rangle = {} & \frac{\pi}{\alpha(1+\delta^2)} \frac{\Gamma_\gamma}{\epsilon_a^3} \frac{q_a}{\sqrt{2\pi}\,\sigma_{\text{TH}}} \frac{2J_{\text{ex}}+1}{2J_{\text{gs}}+1} \\
& \times \left[ \frac{g^0_{aNN}\beta_s + g^3_{aNN}}{(\mu_0 - \frac{1}{2})\beta_s + \mu_1 - \eta} \right]^2 ,
\end{split}
\label{eq:sigma}
\end{equation}
where $\epsilon_a$ and $q_a = \sqrt{\epsilon_a^2 - m_a^2}$ are the energy and momentum of the axion, $\delta = 0.065$ is the E2/M1 mixing ratio, $\Gamma_\gamma = 4.01 \times 10^{-4}$~eV, $J_{\text{gs}} = 3/2$, $J_{\text{ex}} = 5/2$, $\mu_0 = 0.88$ and $\mu_1 = 4.706$ are the isoscalar and isovector nucleon magnetic moments, and $\eta = -1.20$ is the shell-model ratio of the orbital matrix elements~\cite{Haxton1991,Avignone:1988bv}. With Eq.~(\ref{eq:geff}) and $q_a \simeq \epsilon_a$ for $m_a \ll 440$~keV, the cross section depends on the single effective coupling. The resonant enhancement enters through $q_a/\sqrt{2\pi}\sigma_{\text{TH}}$, where $\sigma_{\text{TH}} = \bar{\epsilon}_a \sqrt{k_B T/M_T}$ is the thermal (Doppler) width of the axion line, with $\bar{\epsilon}_a = 440$~keV the centroid energy of the line, $k_B$ the Boltzmann constant, and $M_T$ the mass of the $^{23}$Na nucleus. For the characteristic carbon-burning temperature $T = 10^9$~K, $\sigma_{\text{TH}} = 883$~eV. Evaluating Eq.~(\ref{eq:sigma}) gives
\begin{equation}
\langle \sigma \rangle = 0.533 \times 10^{-40} \sqrt{\frac{10^9\,\text{K}}{T}} \left| \frac{g_{\text{eff}}^{^{23}\text{Na}, aNN}}{10^{-7}} \right|^2 \text{ cm}^2 .
\label{eq:sigmanum}
\end{equation}
The overall expected event rate $R$ (in counts/kg/day) depends on both the emission site (the stellar core) and the absorption site (the detector). It is evaluated as the product of the galactic flux, the absorption cross section, and the number of $^{23}$Na nuclei per kilogram of NaI(Tl), $N_{^{23}\text{Na}} = N_A/M_{\text{NaI}} = 4.02 \times 10^{24}$ nuclei/kg. For the median flux,
\begin{equation}
\begin{split}
R &= \langle \phi_a^{\text{galactic}} \rangle \, \langle \sigma \rangle \, N_{^{23}\text{Na}} \\
  &= 3.96 \times 10^{-6} \left| \frac{g_{\text{eff}}^{^{23}\text{Na}, aNN}}{10^{-7}} \right|^4 \text{counts/kg/day}.
\end{split}
\label{eq:rate}
\end{equation}
Because both the emission in the star and the absorption in the detector are governed by the same coupling, the flux in the optically thin regime and the cross section each scale as $|g_{\text{eff}}^{^{23}\text{Na}, aNN}|^2$ and the expected rate as its fourth power. A substantial improvement of the coupling limit is therefore difficult to achieve by increasing the exposure alone. Equation~(\ref{eq:rate}) holds as long as the carbon-burning stars are transparent to the axions, i.e., for $|g_{\text{eff}}^{^{23}\text{Na}, aNN}| \lesssim 10^{-5}$, beyond which resonant reabsorption in the stellar interior suppresses the flux, as discussed in Sec.~\ref{sec:coupling}.

\section{The NEON experiment}
\label{sec:neon}
\subsection{Detector and data taking}
\label{sec:detector}
While NEON was originally optimized to detect coherent elastic neutrino-nucleus scattering ($\text{CE}\nu\text{NS}$)~\cite{NEON:2022hbk} and reactor-produced dark sector particles~\cite{NEON_PRL2025, NEON_ALP2024}, its NaI(Tl) array is also well suited for the 440~keV galactic axion search.

\begin{figure*}[htbp]
    \centering
     \includegraphics[width=0.8\textwidth]{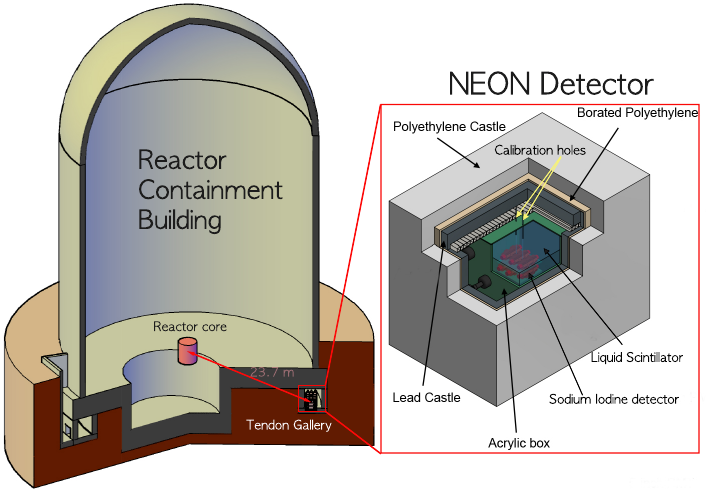}
    \caption{Schematic layout of the NEON experimental setup. The six NaI(Tl) crystals are immersed in the 800\,L liquid scintillator veto, which is surrounded by lead, borated polyethylene, and high-density polyethylene shielding (see text).}
    \label{fig:neon_detector}
\end{figure*}

The NEON facility is situated at the Hanbit Nuclear Power Plant in Yeonggwang, South Korea. The detector array operates within the tendon gallery of reactor unit-6, at a distance of 23.7$\pm$0.3\,m from the center of the 2.8\,GW thermal power reactor core. The tendon gallery is located about 10\,m below ground level and has an overburden of approximately 20\,m water equivalent, which reduces the cosmic-ray muon flux by a factor of about six relative to that at sea level~\cite{NEON:2022hbk}. The reactor core and the tendon gallery are separated by more than 10\,m of concrete shielding. The target consists of six high-purity NaI(Tl) crystal modules fully immersed in 800 liters of a linear alkylbenzene (LAB)-based liquid scintillator (LS)~\cite{Adhikari:2020asl}, which surrounds the crystals with a thickness of about 30\,cm. This active veto system is further enclosed by a multi-layered passive shielding structure comprising 10\,cm (sides) to 15\,cm (top and bottom) of lead, 2.5\,cm of borated polyethylene, and an outermost layer of 20\,cm (sides) to 30\,cm (top and bottom) of high-density polyethylene~\cite{NEON:2022hbk}. The detector setup is shown in Fig.~\ref{fig:neon_detector}. 

Following enhancements to the crystal encapsulation to ensure long-term stability~\cite{NEON:2024Upgrade}, physics data acquisition commenced on April 11, 2022~\cite{NEON_ALP2024}. The data set used for this galactic axion search spans from the start of data taking to January 13, 2025, corresponding to 1007.8 calendar days. During this period, data were collected under both reactor-on and reactor-off conditions, including two scheduled reactor maintenance and refueling outages, from September 26, 2022 to February 22, 2023 and from July 11, 2024 to September 28, 2024.

\begin{figure}[htbp]
    \centering
    \includegraphics[width=\columnwidth]{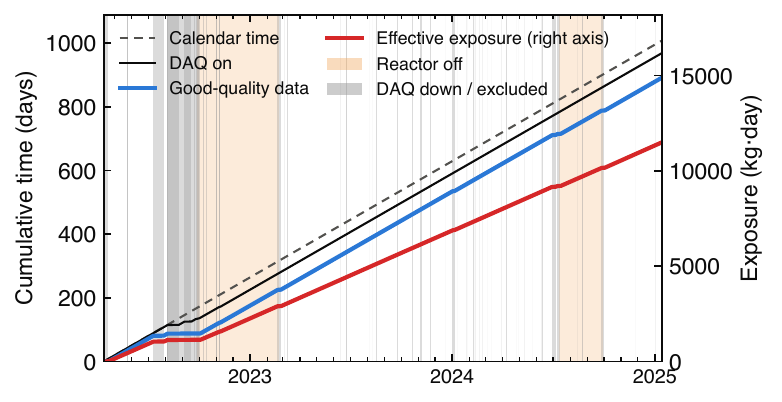}
    \caption{Accumulated data-taking time of NEON from April 11, 2022 to January 13, 2025: calendar time (dashed line), time with the DAQ system in operation (black line), time of the data passing the run-quality selection (blue line), and effective exposure after the hardware and software dead-time corrections (red line, right axis), which reaches 11\,494~kg$\cdot$days. The right axis corresponds to the total crystal mass of 16.70~kg, so that the curves of the left axis translate into exposures for a live-time fraction of one. The shaded areas indicate the reactor-off periods (orange) and the periods with the DAQ system down or with data excluded by the run-quality selection (gray).}
    \label{fig:datataking}
\end{figure}

Overall, the data collection was stable. A few extended downtime periods occurred, primarily due to unexpected facility power outages affecting the high-voltage supply and DAQ modules. Because the reactor security protocols do not permit online remote access to the DAQ system, such interruptions could not always be noticed immediately, which resulted in downtime of up to about one month per year. The accumulated data-taking time and exposure are shown in Fig.~\ref{fig:datataking}. The DAQ system was in operation for 968.6 days, of which 891.3 days passed the run-quality selection and lie outside the periods of reactor power ramp-up and ramp-down, including 210.9 days taken during the reactor-off periods. The data of the first eight days, during which the detector operation was not yet fully stable, were not used in this analysis. After the dead-time corrections described in Sec.~\ref{sec:selection}, these data correspond to an effective exposure of 11\,494~kg$\cdot$days.

The mass, live time, and exposure of each crystal are summarized in Table~\ref{tab:exposure}.

\begin{table*}[htbp]
    \centering
    \caption{Mass, live time, exposure, and single-hit detection efficiency of the 440\,keV $\gamma$ ray in the 400--500\,keV window, obtained from a Geant4 simulation, for the six NaI(Tl) crystals used in this analysis. The live times are corrected for the hardware and software dead times of each crystal. The efficiency given for the total is the exposure-weighted average.}
    \label{tab:exposure}
    \setlength{\tabcolsep}{9pt}
    \renewcommand{\arraystretch}{1.35}
    \begin{tabular}{ccccc}
        \thickhline
        Crystal & Mass (kg) & Live time (days) & Exposure (kg$\cdot$days) & Efficiency \\
        \thickhline
        D1 & 1.67 & 777.4 & 1298.3 & 0.45 \\ \hline
        D2 & 3.34 & 671.1 & 2241.4 & 0.50 \\ \hline
        D3 & 1.67 & 764.5 & 1276.7 & 0.46 \\ \hline
        D4 & 3.34 & 676.3 & 2259.0 & 0.50 \\ \hline
        D5 & 3.34 & 678.6 & 2266.7 & 0.50 \\ \hline
        D6 & 3.34 & 644.1 & 2151.4 & 0.50 \\
        \thickhline
        Total & 16.70 & -- & 11493.6 & 0.49 \\
        \thickhline
    \end{tabular}
\end{table*}

\subsection{Event reconstruction and selection}
\label{sec:selection}
Event triggers in the NEON array are defined by coincident photoelectrons registered in both photomultiplier tubes (PMTs) of a single crystal within a 200\,ns time window. Once triggered, the signals are digitized using 500 MHz flash analog-to-digital converters (FADCs), which capture an 8\,$\mu$s-long waveform including a 2.4\,$\mu$s pre-trigger interval~\cite{COSINE-100:2018rxe}. A large energy deposition in a crystal, such as that from a traversing muon or a high-energy $\gamma$ ray, is followed by phosphorescence events that persist for a considerable time. To mitigate the resulting excessive trigger rates, an event veto logic is implemented in hardware, which imposes a 300\,ms dead time following any energy deposition exceeding $\sim$4\,MeV in a given crystal~\cite{NEON_ALP2024}. This hardware dead time amounts to 5--6\% for the 4-inch-long crystals (D1 and D3) and 9--11\% for the 8-inch-long crystals (D2 and D4--D6). It is evaluated separately for each crystal in each one-hour data block from the monitored rate of such high-energy events. In the offline analysis, a stricter software veto, which includes the hardware dead time, is applied to further suppress phosphorescence events, following the approach developed for low-energy analyses of NaI(Tl) data down to the few-photoelectron level~\cite{COSINE-100:2026flt}: 400\,ms following events above $\sim$3\,MeV and 1\,s following events above $\sim$8\,MeV. Since both vetoes are triggered by the signal amplitude together with the time width over which the signal exceeds that amplitude, these energy thresholds are approximate averages that vary among the crystals.
The live times in Table~\ref{tab:exposure} include only the data passing the run-quality selection and are corrected for this veto. Relative to the calendar time of 1007.8 days, the resulting live-time fractions are 0.76--0.77 for the 4-inch crystals and 0.64--0.67 for the 8-inch crystals, which have higher rates of high-energy events. Relative to the 891.3 days of selected data, the hardware and software vetoes together reduce the live time by 13--14\% for the 4-inch crystals and by 24--28\% for the 8-inch crystals, i.e., the software veto removes about 8\% and 13--16\%, respectively, in addition to the hardware dead time.
 
Accurate energy reconstruction is essential for identifying the 440\,keV axion resonant absorption peak. The energy scale and resolution of each NaI(Tl) module are calibrated using a comprehensive set of internal $\beta$- and $\gamma$-ray peaks from intrinsic radioactive contaminants, supplemented by external sources. For external calibrations, encapsulated sources of $^{241}$Am and $^{22}$Na are periodically deployed into the calibration tubes, providing reference $\gamma$-ray energies at 59.54\,keV, 511\,keV, and 1275\,keV for both the crystals and the liquid scintillator. Furthermore, we exploit prominent background peaks at 49\,keV ($^{210}$Pb), 238\,keV ($^{212}$Pb), 295 and 352\,keV ($^{214}$Pb), 1173\,keV ($^{60}$Co), 1461\,keV ($^{40}$K), 1764 and 2204 keV ($^{214}$Bi), and 2614 keV ($^{208}$Tl). For D4, whose dynode channel has a dynamic range limited to about 1500\,keV, only the peaks below this energy are used. The calibration framework, analogous to the methodology established by the COSINE-100 experiment~\cite{COSINE-100:2024log}, accounts for the nonproportional scintillation response of NaI(Tl) over the full energy range.

During offline analysis, event selection criteria are applied to isolate genuine single-hit signals from backgrounds. Events accompanied by an energy deposition greater than 5\,MeV in the LS veto are rejected as muon candidates. To further discriminate against residual muon phosphorescence and electronic interference, valid crystal waveforms are required to contain more than two distinct single photoelectrons. Additionally, the integrated area below the waveform baseline is restricted, and the leading edge of the trigger pulse must not appear earlier than 2.0\,$\mu$s from the start of the recorded window. Alpha-induced events, primarily from trace U and Th contamination, are removed using the charge-weighted mean time of the scintillation pulse, which is shorter for $\alpha$ particles than for $\beta$ and $\gamma$ events in NaI(Tl)~\cite{kwkim15,Adhikari:2017esn}. The selected events are categorized as single-hit or multiple-hit events, following Ref.~\cite{NEON_ALP2024} except for the LS energy threshold: a multiple-hit event is defined as having accompanying signals with more than four photoelectrons in other crystals or an LS signal exceeding 115\,keV within a 150\,ns coincidence window, and all other events are classified as single-hit events.

\subsection{Background model}
\label{sec:bkgmodel}
A quantitative understanding of the background composition around 440\,keV is required for the signal search. We therefore developed a background model of the NEON crystals covering the energy range of 10--3000\,keV, following the method established for COSINE-100~\cite{cosinebg,COSINE-100:2021bkg,COSINE-100:2024ola}, which uses the same type of NaI(Tl) crystals, and previously applied to the NEON data~\cite{NEON_ALP2024}. The anode (high-gain) channel was used for 10--70\,keV and the dynode (low-gain) channel for 70--3000\,keV. For D4, the dynode channel was used only up to 1500\,keV because of its limited dynamic range, which does not affect the region around 440\,keV. Because of the relatively thin lead shield (10\,cm) and the shallow overburden, the contributions of $\gamma$ rays from the surrounding rock and concrete and of cosmic-ray-induced events are considerably larger than in underground experiments, and both were included in the model.

The energy spectra of the radioactive background components were obtained from a Geant4-based~\cite{GEANT4:2002zbu,Allison:2006ve,Allison:2016lfl} Monte Carlo (MC) simulation that implements the full NEON detector geometry, including the NaI(Tl) crystals and their encapsulation, the PMTs, the LS veto and its container, and the surrounding shielding. The backgrounds are grouped into four categories: (i) \textit{internal} contaminants in the crystals, including bulk and surface contamination and cosmogenically activated isotopes; (ii) \textit{external} contaminants close to the crystals, such as those in the encapsulation materials, PMTs, and LS veto; (iii) \textit{rock gammas}, i.e., $\gamma$ rays from natural radioactivity in the concrete and rock surrounding the tendon gallery that penetrate the shielding; and (iv) \textit{muons}, i.e., energy deposits from cosmic-ray muons and their secondaries that are not removed by the event selection. The spectral shape of the muon-induced events was obtained from data, using the NaI(Tl) spectrum of events accompanied by an LS energy deposit above 80\,MeV. This shape was used for both the single-hit and multiple-hit spectra, with only its normalization determined by the fit. A full simulation of the muon-induced events is in progress. It is computationally demanding, and the limited knowledge of the detailed geometry of the tendon gallery will remain a source of systematic uncertainty. Since the fit yields a muon-induced contribution of less than 1\% of the single-hit events around 440\,keV, this has little impact on the present analysis. To reproduce the detector response, the simulated energy deposits were smeared with the energy-dependent resolution measured for each crystal from the internal and calibration peaks, and the MC events were subjected to the same event classification as the data.

Since the galactic axion flux is constant in time and independent of reactor operation, the background model was constructed for the full data set of 11\,494\,kg$\cdot$days without separating reactor-on and reactor-off periods. The anode and dynode, single-hit and multiple-hit spectra of each crystal were fitted simultaneously with a binned likelihood, using the simulated spectra scaled by their fractional activities. The activities of the internal contaminants were constrained by independent measurements: the $^{232}$Th and $^{238}$U levels from $\alpha$--$\alpha$ time-correlated events of the $^{216}$Po and $^{218}$Po sub-chains, the $^{210}$Pb level from the $\alpha$ rate of its daughter $^{210}$Po, and the $^{40}$K level from the coincidence of 3.2\,keV X-rays with 1461\,keV $\gamma$ rays tagged in the neighboring crystals~\cite{NEON:2022hbk}. The activities of the contaminants in the encapsulation materials and the PMTs were measured with HPGe, ICP-MS, or $\alpha$-counter techniques. These measurements were not made on the materials at the time of their use in the detector, the measured activities of some encapsulation materials have large uncertainties, and some materials could not be measured precisely. To account for these uncertainties, the activities were only loosely bounded in the fit, and the resulting uncertainty of their spectral contributions was included as a systematic uncertainty, as described below. The systematic uncertainties of the model arise mainly from the positions of the contaminants in the encapsulation materials and the PMTs, from the energy calibration and resolution, and from the spectral shape of the rock gammas, and are described in Sec.~\ref{sec:fit_bayesian}. % TODO (student): add references for the rock-gamma simulation

\begin{figure}[htbp]
    \centering
    \includegraphics[width=\columnwidth]{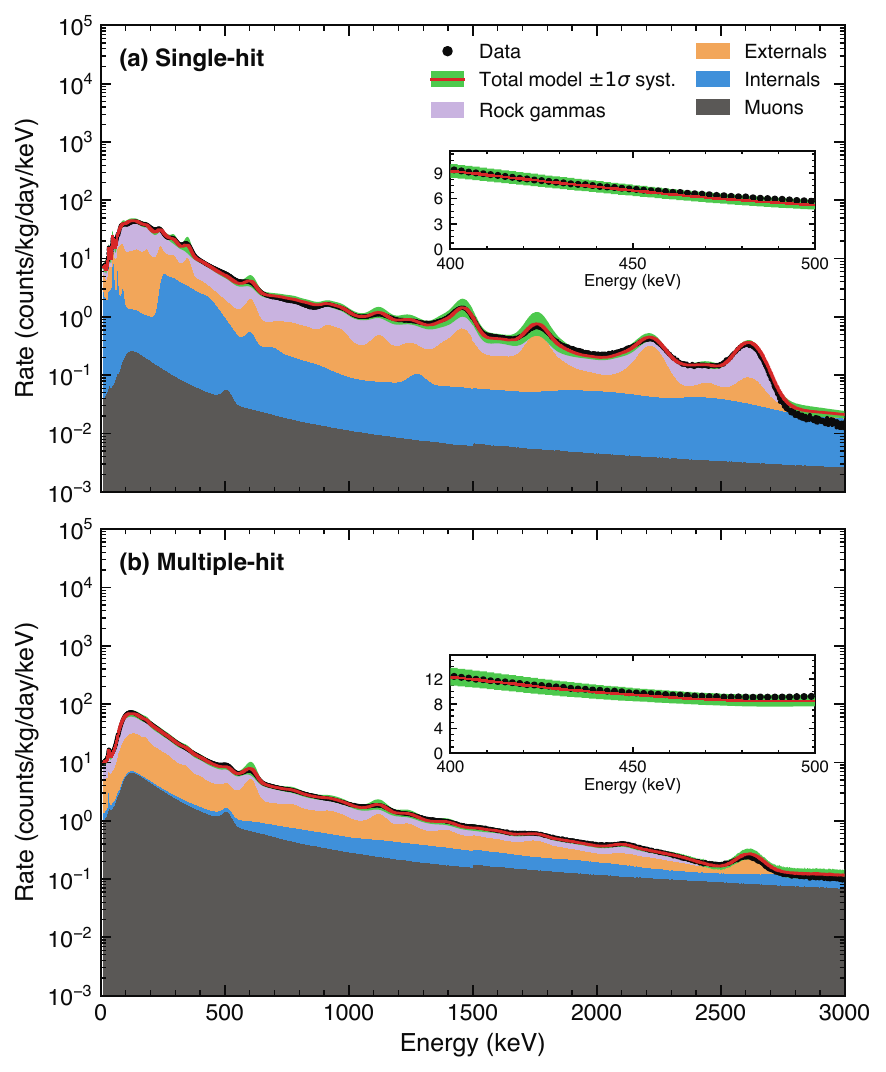}
    \caption{Background model fit for the six crystals combined in the 10--3000\,keV range (10--1500\,keV for D4) for (a) single-hit and (b) multiple-hit events. The measured spectra (black points) are compared with the total model (red line) with its $1\sigma$ systematic uncertainty (green band), and the contributions of internal contaminants, external contaminants, rock gammas, and muons are shown as filled histograms. The insets show a zoom of the 400--500\,keV signal region on a linear scale, comparing the data with the total model and its $1\sigma$ systematic uncertainty.}
    \label{fig:bkgmdl}
\end{figure}

Figure~\ref{fig:bkgmdl} shows the result of the background model fit for the six crystals combined, for both single-hit and multiple-hit events. Around 440\,keV, the background is a smooth continuum dominated by rock gammas, followed by external and internal contaminants, and no known background component produces a peak at this energy. Fast-neutron-induced processes that can populate the 440\,keV level of $^{23}$Na are not included in the model and are discussed in Sec.~\ref{sec:neutron}.

\section{Signal search}
\label{sec:search}
\subsection{Signal model and detection efficiency}
\label{sec:efficiency}
Not every 440\,keV $\gamma$ ray emitted following the resonant absorption deposits its full energy in a single crystal. A fraction escapes the crystal or deposits only part of its energy through Compton scattering, or produces a multiple-hit event. The probability $\varepsilon_c$ for the 440\,keV $\gamma$ ray to be recorded as a single-hit event in the 400--500\,keV fit window was evaluated for each crystal $c$ (D1--D6) with a Geant4 simulation of the NEON detector, in which mono-energetic 440\,keV $\gamma$ rays were generated uniformly throughout the crystal volume, as expected for axion absorption. The event selection is fully efficient at these energies, and the probability that a single-hit signal event is classified as a multiple-hit event because of an accidental coincidence is negligible.
The resulting efficiencies are listed in Table~\ref{tab:exposure}. They range from 0.45--0.46 for the smaller 4-inch crystals (D1 and D3), from which the $\gamma$ ray escapes more easily, to 0.50 for the 8-inch crystals, with an exposure-weighted average of $\bar{\varepsilon} = \sum_c \varepsilon_c M_c t_c / \sum_c M_c t_c = 0.49$.
The efficiencies were included directly in the likelihood: the fit parameter is the axion absorption rate $R$ (counts/kg/day), common to all crystals, and the expected number of detected signal events in crystal $c$ is $R\, \varepsilon_c M_c t_c$.
No additional uncertainty was assigned to the efficiencies obtained from the Geant4 simulation, whereas the effects of the energy calibration and resolution on the signal shape are included in the fit (Sec.~\ref{sec:fit_bayesian}). Because the coupling limit scales as $R^{1/4}$, a relative change of the efficiencies would change it by only a quarter of that amount.

\subsection{Likelihood fit and systematic uncertainties}
\label{sec:fit}
\subsubsection{Bayesian fit with the simulation-based background model}
\label{sec:fit_bayesian}
The signal search was performed using single-hit events in the 400--500\,keV energy window with 1\,keV bins. The window extends at least $2\sigma$ below and $3\sigma$ above the signal peak, where $\sigma$ is the energy resolution, while excluding the 352\,keV $\gamma$-ray peak of $^{214}$Pb and the 511\,keV annihilation peak, whose tails would otherwise dominate the spectral shape at the window edges. The spectra of the six crystals were fitted simultaneously in a Bayesian framework, with the background shape described by the background model. The ten components of the background model with the largest contributions in the 400--500\,keV window were included as individual templates, and the remaining components were summed into a single template. The normalizations of all templates were constrained by the background model fit. The background model fit also includes the 400--500\,keV region. Because a signal would appear as a peak, whereas the background components in this region form a smooth continuum, a possible signal has little influence on the background normalizations obtained from this fit.

The expected number of events in bin $i$ of crystal $c$ is the sum of the signal and background contributions,
\begin{align}
    \mu_{ci}(R, \boldsymbol{\theta}, \boldsymbol{\zeta})
    &= R \,M_{c} t_{c} \, S_{ci} \prod_{k}^{N_{\text{syst}}} \big(1 + \theta_{ck} \, \delta^{S}_{cki}\big) \nonumber \\
    &\quad + \prod_{k}^{N_{\text{syst}}} \big(1 + \theta_{ck} \, \delta^{B}_{cki}\big)
    \sum_{l}^{N_{\text{bkg}}} \big(1 + \zeta_{cl}\big) \, B^{\text{MC}}_{cli},
    \label{eq:model}
\end{align}
where $M_{c}$ and $t_{c}$ are the mass and the live time of crystal $c$ (Table~\ref{tab:exposure}), and $S_{ci}$ is the simulated single-hit spectrum of the 440\,keV $\gamma$ ray per absorbed axion, so that $\sum_{i} S_{ci} = \varepsilon_{c}$ over the fit window. $B^\text{MC}_{cli}$ is the spectrum of background component $l$, normalized to the activity obtained in the background model, and the nuisance parameter $\zeta_{cl}$ adjusts this activity. The parameter $\theta_{ck}$ controls the $k$th systematic uncertainty, with $\delta^{S}_{cki}$ and $\delta^{B}_{cki}$ the corresponding $1\sigma$ relative changes of the signal and background spectra in bin $i$. Each systematic component of the background model, as well as the energy calibration and resolution, is included as a nuisance parameter. The systematic uncertainties of the background model act only on the background templates ($\delta^{S}_{cki} = 0$), whereas the energy calibration and resolution change both the signal and the background spectra, with $\delta^{S}_{cki}$ and $\delta^{B}_{cki}$ evaluated separately from their respective shapes. All nuisance parameters are treated as uncorrelated between crystals. This also applies to sources common to all crystals, such as the rock gammas, because their rate and spectral shape differ between the crystal positions, with the rock-gamma rate around 440\,keV varying by a factor of two, and the correlation between the crystals is not known. The impact of the systematic uncertainties on the upper limit on $R$ is summarized in Table~\ref{tab:syst}. The largest effects come from the energy calibration and the spectral shape of the rock gammas, which increase the limit by 12\% and 9\%, respectively, followed by the positions of the contaminants in the encapsulation materials and in the PMTs, with 7\% and 5\%. All other sources together change the limit by 3.2\%. Including all nuisance parameters increases the limit by 17\%.

The main sources of systematic uncertainty are as follows. (i) Energy calibration: the energy scale at 440\,keV is determined from the nearby internal and calibration peaks with an uncertainty of 4.0\,keV (3.5\,keV for D4). A shift of the energy scale moves the signal peak relative to the background and changes the background shape near the edges of the window, where the tails of the 352\,keV and 511\,keV peaks contribute, and therefore affects both the signal and background templates. (ii) Rock-gamma spectral shape: the rock gammas dominate the background around 440\,keV. Their spectrum after the shielding depends on the depth of the sources in the surrounding rock and concrete and on the proportions of the shielding materials that the $\gamma$ rays traverse, which are not known precisely. The shape uncertainty was estimated from simulations in which these effective parameters were varied. (iii) Contaminant positions in the encapsulation materials: the activities of several encapsulation materials are poorly known (Sec.~\ref{sec:bkgmodel}). With the activities constrained to the measured values, the difference between the spectral shapes obtained with the contaminants in the encapsulation material closest to the crystal and in the one farthest from it was taken as the systematic uncertainty. The location changes the fraction of $\gamma$ rays reaching the crystal and their scattering before detection. Because these components contribute to the continuum around 440\,keV with spectral shapes different from those of the dominant rock gammas, their uncertainty changes the shape of the background under the signal peak, and its size differs considerably between the crystals. (iv) Contaminant positions in the PMTs: in the same way, the activities of the PMTs were constrained
 to their measured values and the contaminants were placed close to or far from the crystal. The remaining sources, such as the position of the dust contaminants in the LS, the spectral shape of the muon-induced events, the activities of the PMT bases, and the energy resolution, have little effect, because the corresponding components contribute only a small fraction of the background around 440\,keV, and the resolution uncertainty, 0.9--2.0\,keV for a peak width of 15--20\,keV, changes the signal shape only slightly.

\begin{table*}[htbp]
    \centering
    \caption{Change of the 90\% CL upper limit on $R$ when only the nuisance parameters of the corresponding source, one per crystal, are included in the fit, relative to the fit without systematic uncertainties. The four sources with the largest impact are listed individually. ``Others'' combines in quadrature the remaining sources, such as the position of the dust contaminants in the LS, the muon-induced spectral shape, the activities of the PMT bases, and the energy resolution. The total is the change of the limit when all sources are included together and is not a quadrature sum.}
    \label{tab:syst}
    \setlength{\tabcolsep}{9pt}
    \renewcommand{\arraystretch}{1.35}
    \begin{tabular}{lc}
        \thickhline
        Source & Change of the upper limit (\%) \\
        \thickhline
        Energy calibration & 12.1 \\ \hline
        Rock-gamma spectral shape & 9.3 \\ \hline
        Contaminant positions in the encapsulation materials & 6.7 \\ \hline
        Contaminant positions in the PMTs & 4.5 \\ \hline
        Others & 3.2 \\
        \thickhline
        Total & 17.1 \\
        \thickhline
    \end{tabular}
\end{table*}

\begin{figure*}[htbp]
    \centering
     \includegraphics[width=\textwidth]{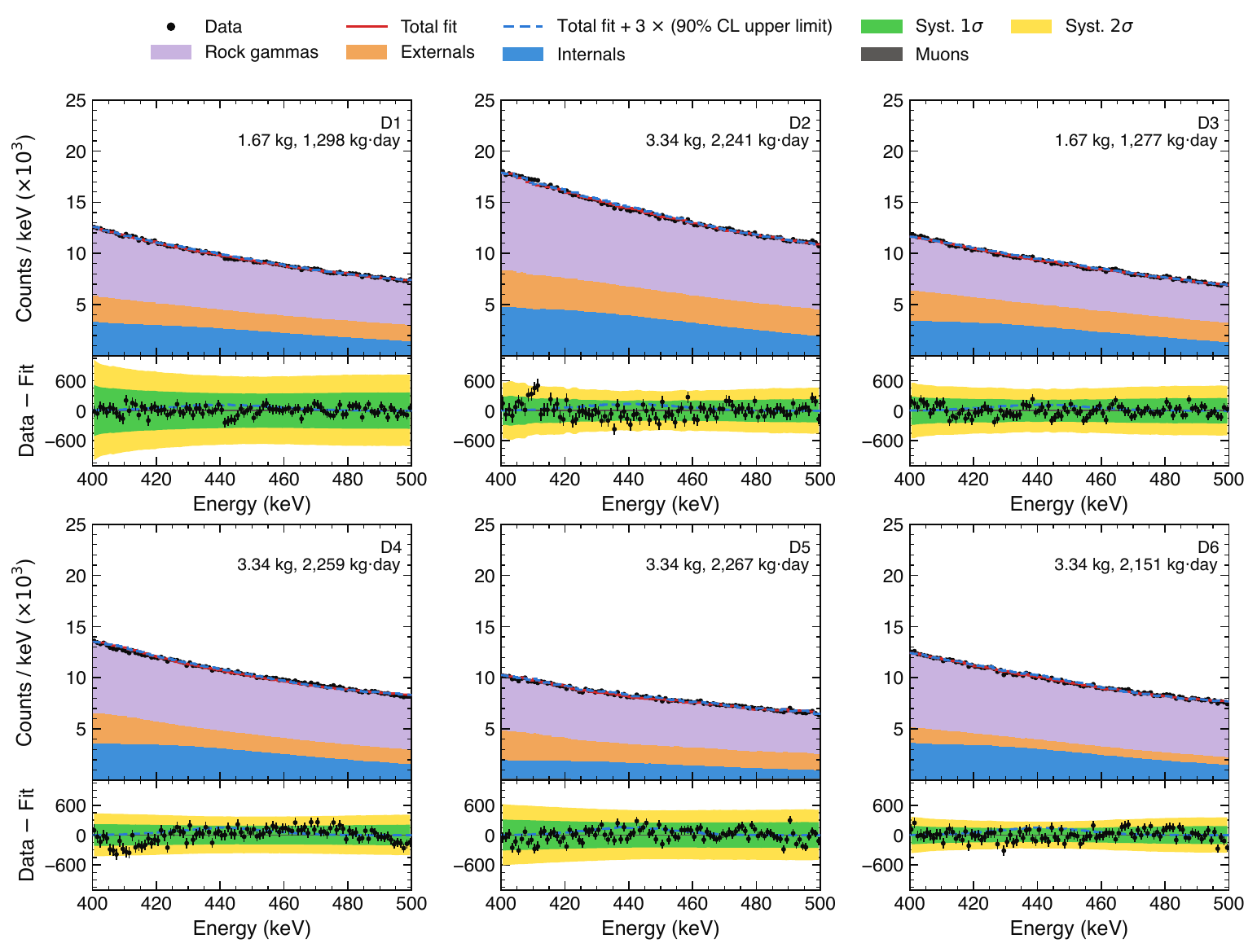}
    \caption{Result of the simultaneous Bayesian fit to the 400--500\,keV single-hit spectra of the six NaI(Tl) crystals, D1--D6. The mass and exposure of each crystal are given in its panel. The data (black points) are compared with the total fit (red line) built with the best-fit values of all parameters, and the fitted contributions of rock gammas, internal and external contaminants, and muons are shown as filled histograms. The blue dashed line shows the total fit with an additional axion signal corresponding to three times the 90\% CL upper limit on the absorption rate $R$. The lower panels show the residuals of the data with respect to the best fit. The green and yellow bands indicate the post-fit $1\sigma$ and $2\sigma$ systematic uncertainties of the total fit.}
    \label{fig:spectrum_fits_crystal}
\end{figure*}

The likelihood is the product of Poisson probabilities over all crystals and energy bins,
\begin{equation}
    \mathcal{L}(\mathbf{n} \, | \, R, \boldsymbol{\theta}, \boldsymbol{\zeta})
    = \prod_{c}^{N_\text{crystal}} \prod_{i}^{N_\text{bin}}
    \frac{\mu_{ci}^{\, n_{ci}} \, e^{-\mu_{ci}}}{n_{ci}!},
    \label{eq:likelihood}
\end{equation}
where $n_{ci}$ is the observed number of events. The nuisance parameters are constrained by Gaussian priors,
\begin{equation}
    \pi(\boldsymbol{\theta}, \boldsymbol{\zeta})
    = \prod_{c}^{N_\text{crystal}}
    \prod_{k}^{N_\text{syst}} \exp \! \Big[-\frac{\theta_{ck}^2}{2}\Big]
    \prod_{l}^{N_\text{bkg}} \exp \! \Big[-\frac{\zeta_{cl}^2}{2\xi_{cl}^2}\Big],
    \label{eq:prior}
\end{equation}
where $\xi_{cl}$ is the relative uncertainty of the activity of component $l$ from the background model fit. The posterior probability density of the absorption rate is obtained by marginalizing over the nuisance parameters,
\begin{equation}
    P(R \,|\, \mathbf{n}) = N \int d \boldsymbol{\theta} \int d \boldsymbol{\zeta} \; \mathcal{L}(\mathbf{n} \,|\, R, \boldsymbol{\theta}, \boldsymbol{\zeta})
    \, \pi(\boldsymbol{\theta}, \boldsymbol{\zeta}) \, \pi(R),
    \label{eq:posterior}
\end{equation}
where the prior $\pi(R)$ is constant for $R \geq 0$ and zero otherwise, and $N$ normalizes the posterior to unity. The multidimensional integration was performed with the Markov chain Monte Carlo (MCMC) method using the Metropolis--Hastings algorithm~\cite{Metropolis1953,Hastings1970}, as implemented in the Bayesian tool developed for COSINE-100 analyses~\cite{COSINE-100:2021xqn,COSINE-100:2024nfa,COSINE-100:2025wimp}. The fits of the individual crystals are shown in Fig.~\ref{fig:spectrum_fits_crystal}.

\subsubsection{Cross-check with an empirical background model}
\label{sec:fit_pol3}
As a cross-check independent of the simulation-based background model, the signal search was repeated with an empirical description of the background. The single-hit spectra of the six crystals in the 400--500\,keV window, in 1\,keV bins, were fitted simultaneously with a binned Poisson likelihood, with the background of each crystal described by a third-order polynomial in energy and the signal by a Gaussian peak whose area in crystal $c$ is $R\,\varepsilon_c M_c t_c$. The peak position and width in each crystal were treated as nuisance parameters, constrained by Gaussian terms centered at 440\,keV and at the resolution measured at this energy ($\sigma = 14.6$--19.6\,keV), with widths of 3.5--4.0\,keV and 0.9--2.0\,keV reflecting the uncertainties of the energy calibration and resolution, respectively. The likelihood was scanned over $R \geq 0$, and at each value of $R$ it was maximized with respect to the nuisance parameters. The resulting profile likelihood, multiplied by a flat prior for $R \geq 0$, was normalized to give the posterior probability density of $R$, and the upper limit was taken as the 90\% quantile of its cumulative distribution.

\subsection{Neutron-induced 440\,keV backgrounds}
\label{sec:neutron}
Besides the axion signal, nuclear reactions induced by fast neutrons can populate the 440\,keV level of $^{23}$Na in the crystals themselves and thus produce $\gamma$ rays at the signal energy. Two processes are relevant.

First, inelastic neutron scattering, $^{23}$Na$(n,n'\gamma)$, directly excites the 440\,keV level for neutron energies above the threshold of $E_n = 440\,\text{keV} \times (1 + m_n/M_{^{23}\text{Na}}) \simeq 459$\,keV. The de-excitation $\gamma$ ray is emitted promptly, together with the recoiling $^{23}$Na nucleus in the same crystal. Because the nuclear recoil energy is strongly quenched in NaI(Tl)~\cite{Xu:2015wha,Joo:2018hom,Lee:2024unz}, such events produce a peak at, or slightly above, 440\,keV, possibly somewhat broadened by the varying recoil energy, that is nearly indistinguishable from the axion signal in a single-hit spectrum.

Second, the charge-exchange reaction $^{23}$Na$(n,p)^{23}$Ne, with a threshold of $E_n \simeq 3.75$\,MeV ($Q = -3.59$\,MeV), produces $^{23}$Ne, which $\beta^-$ decays with a half-life of 37.2\,s to $^{23}$Na ($Q_\beta = 4.38$\,MeV), populating the 440\,keV level in about 32\% of the decays. Since the $\beta$ electron is emitted in coincidence with the 440\,keV $\gamma$ ray and is in most cases fully absorbed in the same crystal, these decays contribute predominantly to a continuum above 440\,keV. Only events in which the $\beta$ electron deposits little energy contribute to the 440\,keV peak. For the 3.94\,MeV endpoint of the $\beta$ transition to the 440\,keV level, only about 0.2\% of the electrons have kinetic energies below 60\,keV, and a comparable fraction escapes from near the crystal surface. Together with the 32\% branching ratio and the $\gamma$-ray detection efficiency, fewer than about $10^{-3}$ of the $^{23}$Ne decays contribute to the 440\,keV peak. Moreover, because of its higher threshold and smaller cross section (tens of mb, compared with about 0.5~b for the 440\,keV $\gamma$-ray production in $(n,n'\gamma)$~\cite{Brown:2018jhj}), the $^{23}$Ne production rate is expected to be at most a few percent of the $(n,n'\gamma)$ rate. This process is therefore negligible compared with inelastic scattering, and only the latter is considered below.

Fast neutrons at the NEON site can originate from the reactor core, from cosmic-ray muons interacting in the surrounding concrete and shielding materials, and from $(\alpha,n)$ reactions and spontaneous fission in the surrounding materials. The reactor-correlated contribution is expected to be strongly suppressed by the 23.7\,m distance to the core, the concrete structure of the tendon gallery, and the polyethylene, borated polyethylene, lead, and LS layers of the shielding. Indeed, the NEOS experiment, operated at a similar distance from the core in the tendon gallery of the neighboring reactor unit-5, observed no significant reactor-correlated $\gamma$-ray or neutron backgrounds and found consistent fast-neutron rates during reactor-on and reactor-off periods~\cite{NEOS:2016wee,NEOS:2016kan,NEON:2022hbk}. A quantitative prediction of the $(n,n'\gamma)$ rate in the crystals would require the energy spectrum of the fast neutrons at the site, which is not known, and a simulation of their transport through the shielding. We therefore examine possible neutron-induced contributions directly with the data. Any such contribution would be fitted as part of the signal and therefore would increase, rather than decrease, the extracted upper limit, so neglecting it makes the present limit conservative.

As a first test of a reactor-correlated contribution, we compared the data taken with the reactor in operation and during the refueling outages. The reactor-on and reactor-off data correspond to exposures of 8771 and 2723~kg$\cdot$days, respectively.
The reactor-on and reactor-off spectra of the six crystals were fitted simultaneously with the empirical model of Sec.~\ref{sec:fit_pol3}, using independent background polynomials for each crystal and reactor state and two signal-like components at 440\,keV: a time-independent rate common to both states, $R_{\text{const}}$, and an additional rate present only during reactor operation, $R_{\text{reac}}$. Both rates are given in counts/kg/day after correction for the detection efficiencies and were allowed to take negative values.

\begin{figure}[htbp]
    \centering
    \includegraphics[width=\columnwidth]{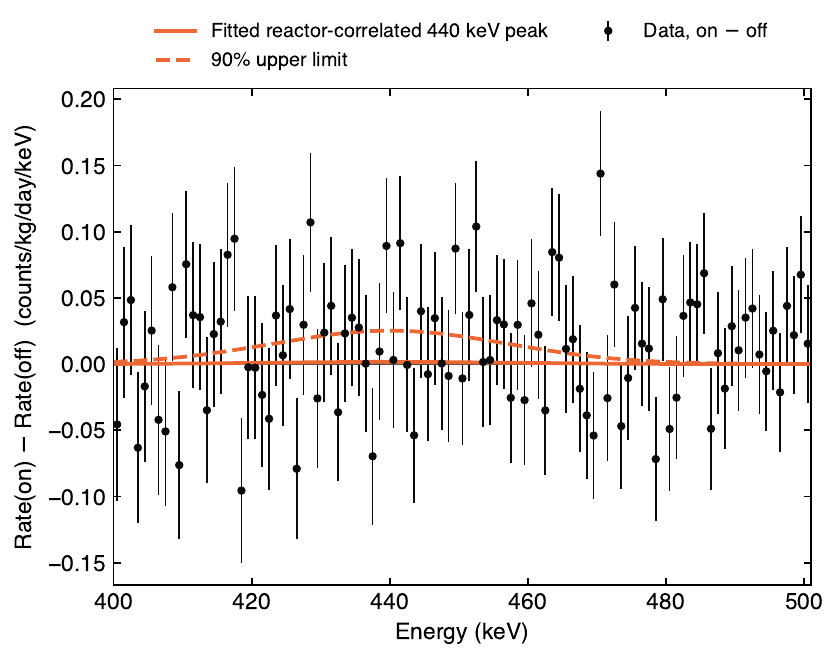}
    \caption{Difference between the single-hit energy spectra taken with the reactor on and off, summed over the six crystals and normalized to the respective exposures. The solid line shows the fitted reactor-correlated 440\,keV component and the dashed line its 90\% CL upper limit.}
    \label{fig:onoff}
\end{figure}

The fit yields $R_{\text{reac}} = 0.1 \pm 1.3$~counts/kg/day, consistent with zero, corresponding to $R_{\text{reac}} < 2.2$~counts/kg/day at 90\% CL, obtained from the Gaussian likelihood restricted to the physical region $R_{\text{reac}} \geq 0$. Separate fits of the reactor-on and reactor-off data give $R_{\text{on}} = -0.1 \pm 0.6$ and $R_{\text{off}} = -0.2 \pm 1.1$~counts/kg/day. As shown in Fig.~\ref{fig:onoff}, the difference between the reactor-on and reactor-off spectra is consistent with zero over the entire fit window, indicating no reactor-correlated contribution to either the 440\,keV region or the underlying continuum at the present level of sensitivity.

A complementary test, which is sensitive also to reactor-independent sources such as muon-induced neutrons, uses multiple-hit events, in which energy is also deposited in other crystals or in the LS.
An axion absorbed in a crystal produces only the 440\,keV $\gamma$ ray, and its full-energy deposition in a single crystal leaves no energy elsewhere in the detector. Apart from accidental coincidences, the axion signal therefore appears only in the single-hit spectrum. In contrast, the processes that populate the 440\,keV level through fast neutrons or muons are accompanied by other particles. In $^{23}$Na$(n,n'\gamma)$ events, the scattered neutron can deposit energy through further scatterings in other crystals or in the LS, and neutrons produced by muons are accompanied by the muon itself or by other secondary particles that can reach the LS. Such processes would thus produce a 440\,keV peak in the multiple-hit spectrum in addition to any contribution to the single-hit spectrum. Events in which a muon traverses the LS appear predominantly as multiple-hit events, whereas for fast neutrons, including those produced by muons outside the detector, the sharing between the two depends on the neutron energy spectrum. The multiple-hit spectrum therefore serves as a control sample for neutron- and muon-induced 440\,keV backgrounds.

\begin{figure}[htbp]
    \centering
    \includegraphics[width=\columnwidth]{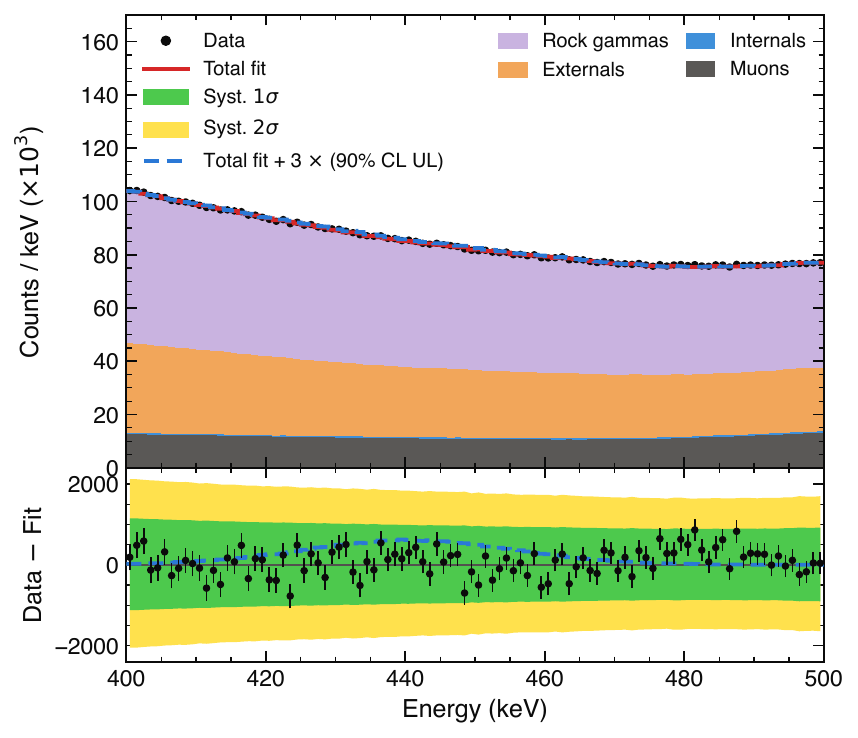}
    \caption{Cross-check with multiple-hit events. (top) Summed multiple-hit energy spectrum of the six crystals, overlaid with the best fit of the Bayesian analysis (red line) and the best fit with an additional 440\,keV peak corresponding to three times the 90\% CL upper limit (blue dashed line). The upper limit corresponds to $3.76 \times 10^3$ detected peak events, or 0.33~counts/kg/day, without efficiency correction. The fitted background components are shown as filled histograms. (bottom) Residuals of the data with respect to the best fit, compared with the same peak. The green and yellow bands indicate the post-fit $1\sigma$ and $2\sigma$ systematic uncertainties of the total fit.}
    \label{fig:spectrum_fits_multihit}
\end{figure}

The multiple-hit spectra of the six crystals in the 400--500\,keV window were fitted with the same Bayesian procedure as the single-hit search, with the background described by the multiple-hit background model and a peak at 440\,keV with the same shape as the single-hit signal. The result, summed over the six crystals, is shown in Fig.~\ref{fig:spectrum_fits_multihit}. The posterior probability density of the 440\,keV peak has its maximum at zero, and the data show no indication of a 440\,keV peak in the multiple-hit events. Because the fraction of 440\,keV events that appear as multiple-hit events depends on the process producing them and, for neutron-induced events, on the unknown energy spectrum of the neutrons, and therefore cannot be evaluated reliably, the multiple-hit result is given as the number of detected events in the peak, without correction for a detection efficiency. The 90\% CL upper limit is $3.76 \times 10^3$ detected events for the total exposure, or 0.33~counts/kg/day. For comparison, the single-hit limit of $1.00 \times 10^4$ absorbed events corresponds, with the single-hit detection efficiency of 49\%, to $4.9 \times 10^3$ detected events, or 0.43~counts/kg/day. Thus, neither the reactor-on/off comparison nor the multiple-hit events show evidence for a neutron- or muon-induced 440\,keV contribution. Based on these tests, no additional background component producing a 440\,keV peak was included in the background model.

\section{Results}
\label{sec:results}
\subsection{Upper limit on the signal rate}
\label{sec:ratelimit}
\begin{figure}[htbp]
    \centering
        \includegraphics[width=\columnwidth]{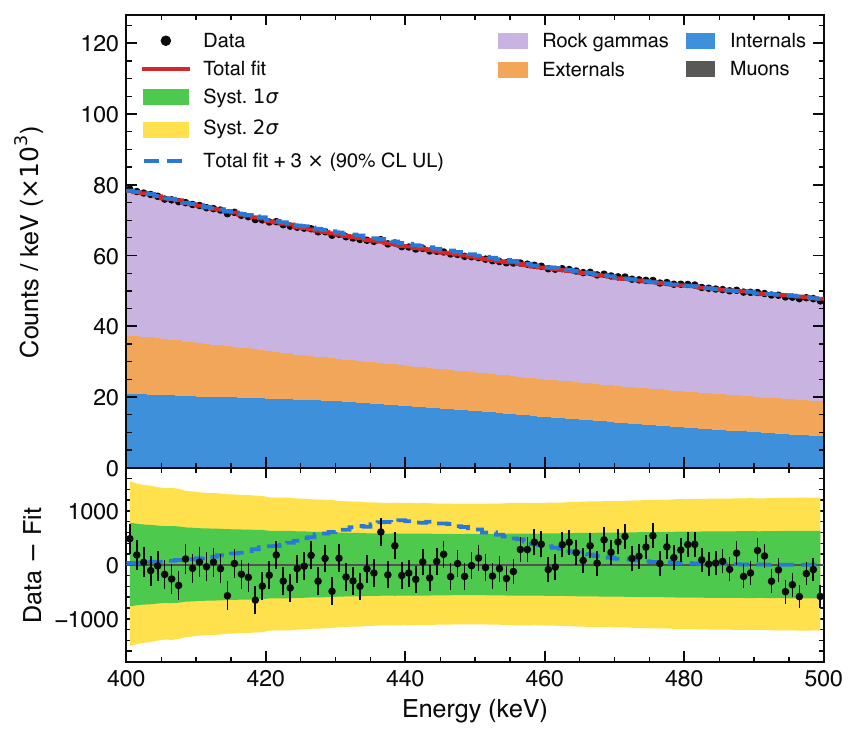}
    \caption{(top) Summed single-hit energy spectrum of the six crystals (D1--D6, total exposure of 11\,494\,kg$\cdot$days), overlaid with the best fit of the Bayesian analysis (red line) and the best fit with an additional signal corresponding to three times the 90\% CL upper limit on the absorption rate (blue dashed line). The upper limit corresponds to $1.00 \times 10^4$ absorbed events, or 0.87~counts/kg/day. The fitted background components are shown as filled histograms. (bottom) Residuals of the data with respect to the best fit, compared with the same signal. The green and yellow bands indicate the post-fit $1\sigma$ and $2\sigma$ systematic uncertainties of the total fit. This figure is also shown in the companion Letter~\cite{NEON_Na23_PRL}.}
    \label{fig:spectrum_fits}
\end{figure}

Figure~\ref{fig:spectrum_fits} shows the single-hit spectrum summed over the six crystals together with the result of the Bayesian fit. No statistically significant excess at 440~keV was found in the 11\,494~kg$\cdot$days exposure. Throughout this paper we quote results in terms of the efficiency-corrected number of absorbed axion events, $N_{\text{abs}} = R \sum_c M_c t_c$, which is related to the number of detected signal events by the exposure-weighted average efficiency, $N_{\text{det}} = \bar{\varepsilon}\, N_{\text{abs}}$.

\begin{figure}[htbp]
    \centering
    \includegraphics[width=\columnwidth]{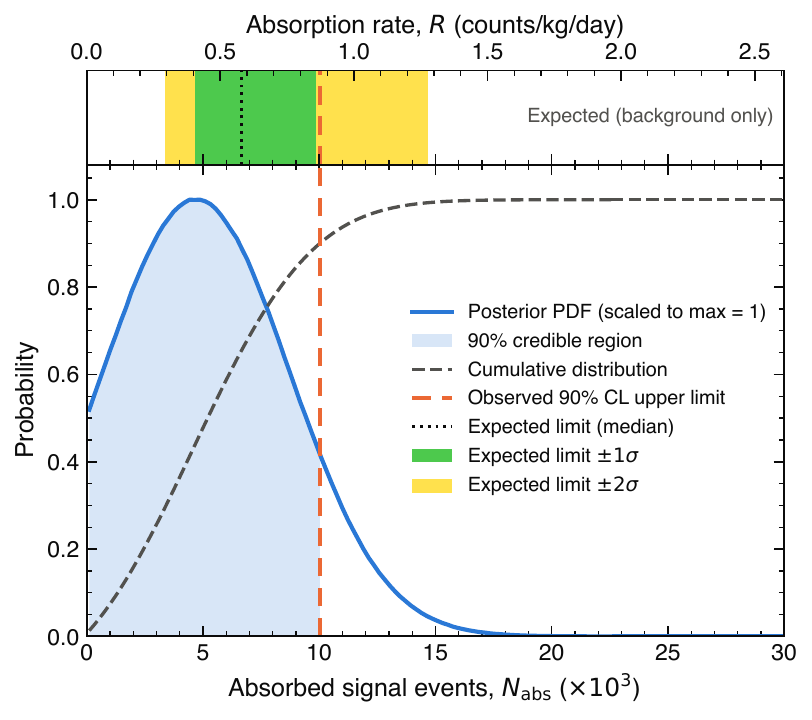}
    \caption{(bottom) Posterior probability density (blue line, scaled to a maximum of one) and cumulative distribution (gray dashed line) of the number of absorbed axion events, $N_{\text{abs}} = R \sum_c M_c t_c$, obtained from the Bayesian fit by marginalizing over all nuisance parameters. The shaded area shows the 90\% credible region, and the vertical dashed line indicates the observed 90\% CL upper limit of $1.00 \times 10^4$ absorbed events, corresponding to an axion absorption rate of 0.87 counts/kg/day (top axis). (top) Expected sensitivity: the median (dotted line) and the $\pm 1\sigma$ (green) and $\pm 2\sigma$ (yellow) bands of the 90\% CL upper limits obtained from 1000 background-only pseudo-experiments. This figure is also shown in the companion Letter~\cite{NEON_Na23_PRL}.}
    \label{fig:posterior_limit}
\end{figure}

The posterior probability density of the signal [Eq.~(\ref{eq:posterior})] is shown in Fig.~\ref{fig:posterior_limit}. Its most probable value is $N_{\text{abs}} = (4.7^{+3.5}_{-3.3}) \times 10^3$, or $R = 0.41^{+0.30}_{-0.29}$~counts/kg/day, where the uncertainties give the smallest interval containing 68\% of the posterior probability. This small upward fluctuation is not significant: at $N_{\text{abs}} = 0$ the posterior is still 50\% of its maximum. We therefore derive an upper limit on the signal. The cumulative distribution yields a 90\% Bayesian credible upper limit, denoted 90\% CL throughout this paper (for other experiments, CL refers to the confidence level of the respective analysis), of $N_{\text{abs}} < 1.00 \times 10^4$ absorbed axion events, corresponding to an upper limit on the axion absorption rate of
\begin{equation}
R < 0.87~\text{counts/kg/day} \quad (90\%~\text{CL}).
\end{equation}
To evaluate the sensitivity of the search, 1000 background-only pseudo-experiments were generated from the background model, with the nuisance parameters sampled from their Gaussian priors and the bin contents from Poisson distributions, and analyzed with the same Bayesian procedure.
The median of the resulting 90\% CL upper limits is 0.58~counts/kg/day, and 68\% (95\%) of the pseudo-experiments yield limits between 0.41 and 0.86 (0.29 and 1.28)~counts/kg/day, as shown in the top panel of Fig.~\ref{fig:posterior_limit}. The observed limit, 0.87~counts/kg/day, is 1.5 times the median and lies at the upper edge of the $1\sigma$ band, with 85\% of the pseudo-experiments giving a lower limit, consistent with the small upward fluctuation of the data. The median expected limit corresponds to a coupling sensitivity of $|g_{\text{eff}}^{^{23}\text{Na}, aNN}| \approx 2.0 \times 10^{-6}$, compared with the observed $2.26 \times 10^{-6}$ (Sec.~\ref{sec:coupling}).

\begin{figure}[htbp]
    \centering
        \includegraphics[width=\columnwidth]{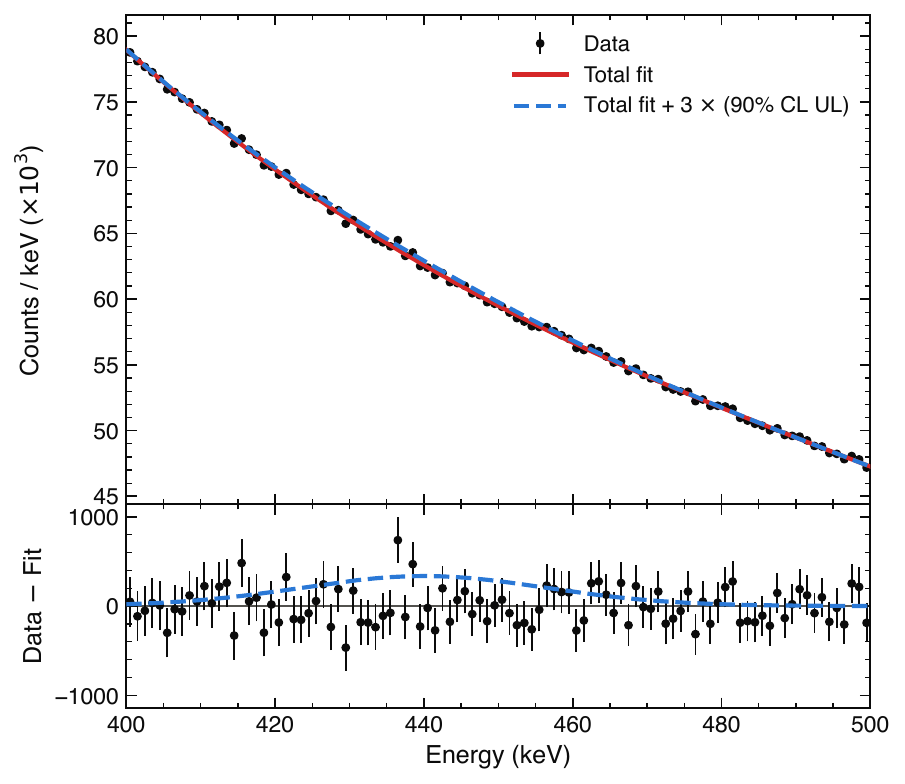}
    \caption{Cross-check with the empirical background model. (top) Summed single-hit energy spectrum of the six crystals in 1~keV bins, overlaid with the best fit with third-order polynomial backgrounds (red line) and the best fit with an additional signal corresponding to three times the resulting 90\% CL upper limit (blue dashed line). The upper limit corresponds to $9.57 \times 10^3$ absorbed events, or 0.83~counts/kg/day. (bottom) Residuals of the data with respect to the best fit, compared with the same signal.}
    \label{fig:spectrum_fits_pol3}
\end{figure}

The cross-check with the empirical background model, shown in Fig.~\ref{fig:spectrum_fits_pol3}, gives $R < 0.83$~counts/kg/day ($N_{\text{abs}} < 9.57 \times 10^3$) at 90\% CL, close to the main result. When $R$ is allowed to take negative values, this fit gives $R = -0.14 \pm 0.55$~counts/kg/day, compatible with zero. Because both fits use the same data, the difference from the most probable value of the main fit, $0.41^{+0.30}_{-0.29}$~counts/kg/day, reflects the different descriptions of the background under the peak. It is comparable to the uncertainty of the empirical fit, which has more freedom in the background shape, and the two results are consistent. The polynomial backgrounds are constrained only by the data in the 400--500\,keV window and can partly absorb a peak of 15--20\,keV width, which results in a considerably larger uncertainty on $R$ than in the main fit, in which the background shape is determined by the background model over the full energy range. The similar upper limits thus result from a broader posterior that is shifted toward lower values, and their agreement is partly coincidental. Neither fit shows a significant signal. Because the signal rate scales as the fourth power of the coupling, the corresponding coupling limits differ by only about 1\%. In the following, we use the result of the Bayesian analysis.

\subsection{Limit on the effective axion-nucleon coupling}
\label{sec:coupling}
Equation~(\ref{eq:rate}) allows the measured limit on $R$ to be converted into a limit on the effective coupling. The expected number of detected signal events is $S(g, \phi) = \phi\, \langle \sigma \rangle N_{^{23}\text{Na}} \sum_c \varepsilon_c M_c t_c$, with $\sum_c \varepsilon_c M_c t_c = 5632$~kg$\cdot$days, which scales as $|g_{\text{eff}}^{^{23}\text{Na}, aNN}|^4$ through Eqs.~(\ref{eq:fluxmedian}) and (\ref{eq:sigmanum}). To account for the statistical nature of the galactic flux, the likelihood obtained from the spectral fit, $\mathcal{L}(S)$, was marginalized over the flux distribution of Eq.~(\ref{eq:fluxpdf}),
\begin{equation}
\mathcal{L}(g) = \int \mathcal{L}\big(S(g, \phi)\big)\, P[\phi]\, d\phi ,
\end{equation}
and a 90\% CL upper limit on the expected signal was derived assuming a prior flat in the expected signal rate, i.e., flat in $|g_{\text{eff}}^{^{23}\text{Na}, aNN}|^4$, consistent with the treatment of the signal counts. In this transparent regime, this yields the 90\% CL lower boundary of the excluded couplings,
\begin{equation}
|g_{\text{eff}}^{^{23}\text{Na}, aNN}| > 2.26 \times 10^{-6} \quad (90\%~\text{CL}).
\end{equation}
Fixing the flux to its median value gives $2.17 \times 10^{-6}$, and fixing it to the most probable value $\phi_0$ gives $2.29 \times 10^{-6}$. Since $\langle \sigma \rangle \propto T^{-1/2}$ and $S \propto |g_{\text{eff}}^{^{23}\text{Na}, aNN}|^4$, the limit depends only weakly on the temperature of the axion source through the thermal width of the axion line, scaling as $T^{1/8}$. Varying $T$ between $0.7 \times 10^9$~K and $1.2 \times 10^9$~K changes the limit by $-4\%$ to $+2\%$. The temperature dependence of the emission is included in the flux model of Ref.~\cite{Haxton_Na23_Arxiv2}. Only the statistical distribution of the flux, $P[\phi]$, is taken into account in the present limit. Uncertainties of the underlying model of the galactic population of carbon-burning stars, such as their number, their $^{23}$Na yields, and their core temperatures, are not included. Because the expected signal scales as $|g_{\text{eff}}^{^{23}\text{Na}, aNN}|^4$, a change of the flux by a factor of two would change the lower boundary of the excluded couplings by a factor of $2^{1/4} \approx 1.19$.

For $|g_{\text{eff}}^{^{23}\text{Na}, aNN}| \gtrsim 10^{-5}$, the $|g_{\text{eff}}^{^{23}\text{Na}, aNN}|^4$ scaling of Eq.~(\ref{eq:rate}) breaks down, because the mean free path of the axions becomes shorter than the size of the carbon-burning region and they are reabsorbed before escaping it~\cite{Haxton_Na23_Arxiv1,Haxton_Na23_Arxiv2}. In this regime only axions produced near the outer edge of the carbon-burning region, emitted approximately radially outward, can reach Earth, and the flux eventually decreases with increasing coupling. The expected number of axion events including this stellar opacity, as a function of $|g_{\text{eff}}^{^{23}\text{Na}, aNN}|$ for the median flux, was taken from the calculation of Ref.~\cite{Haxton_Na23_Arxiv2} and rescaled to the NEON exposure and detection efficiency. This calculation evolves an ensemble of carbon-burning progenitors and integrates the escape probability over the stellar interior, accounting for resonant reabsorption on $^{23}$Na as well as Compton scattering and the Primakoff process with DFSZ couplings for $\sin^2\beta = 0.5$. In the transparent regime the extracted curve agrees with Eq.~(\ref{eq:rate}) to better than 0.3\%. Requiring the expected signal to exceed the 90\% CL upper limit, with the flux distribution of Eq.~(\ref{eq:fluxpdf}) taken into account as above, yields the excluded range
\begin{equation}
2.26 \times 10^{-6} < |g_{\text{eff}}^{^{23}\text{Na}, aNN}| < 1.26 \times 10^{-2} \quad (90\%~\text{CL}).
\end{equation}
The upper boundary depends mildly on the axion couplings to electrons and photons: if only resonant reabsorption on $^{23}$Na is considered, it moves to $1.36 \times 10^{-2}$.
This excluded band spans nearly four orders of magnitude in the coupling and covers a large part of the region above the SN1987A cooling bound, where the existing constraints rely mainly on SN1987A, as discussed in Sec.~\ref{sec:isospin}.

\subsection{Interpretation for QCD axions}
\label{sec:qcd}
For QCD axions, the nucleon couplings and the axion mass are determined by the decay constant $f_a$ \cite{Haxton_Na23_Arxiv2},
\begin{equation}
\begin{split}
(g_{app},\, g_{ann}) &= \frac{m_N}{f_a}\,(C_p,\, C_n), \\
m_a &= 6.07~\text{MeV}\,\frac{m_N}{f_a},
\end{split}
\end{equation}
with $(C_p, C_n) = (-0.47, -0.02)$ for the KSVZ axion~\cite{GrilliDiCortona2016} and
\begin{equation}
(C_p,\, C_n) = (-0.182 - 0.435\sin^2\beta,\; -0.160 + 0.414\sin^2\beta)
\end{equation}
for the DFSZ axion~\cite{GrilliDiCortona2016,Haxton_Na23_Arxiv2}. The effective coupling [Eq.~(\ref{eq:geff})] is therefore proportional to the axion mass, with $|g_{\text{eff}}^{^{23}\text{Na}, aNN}| = 7.72 \times 10^{-8}\,(m_a/\text{eV})$ for KSVZ and $2.84$, $6.63$, and $10.4 \times 10^{-8}\,(m_a/\text{eV})$ for DFSZ with $\sin^2\beta = 0$, 0.5, and 1, respectively.

Two effects that are negligible for light axions were included when converting the coupling limits into mass limits. First, for a massive axion the emission and absorption rates are suppressed by $(q_a/\epsilon_a)^3$ [Eq.~(15) of Ref.~\cite{Haxton_Na23_Arxiv2}] and $q_a/\epsilon_a$ [Eq.~(\ref{eq:sigma})], respectively, giving an overall factor $(q_a/\epsilon_a)^4$ in the signal rate. Second, the axion can decay into two photons during propagation from the galactic sources to Earth, with rate $\Gamma_{a\gamma\gamma} = g_{a\gamma\gamma}^2 m_a^3/64\pi$ and $g_{a\gamma\gamma} = (\alpha/2\pi f_a)(E/N - 1.92)$, where $E/N = 0$ (KSVZ) and $8/3$ (DFSZ). The survival probability is $\exp(-d/L_{\text{dec}})$, with the boosted decay length $L_{\text{dec}} = (q_a/m_a)\,\hbar c/\Gamma_{a\gamma\gamma} \propto m_a^{-6}$. For the KSVZ axion, $L_{\text{dec}}$ decreases from about 4~kpc at $m_a = 1$~keV to 0.3~kpc at 1.5~keV and thus becomes shorter than the distances to the galactic carbon-burning stars, so that the decay, rather than the stellar opacity, determines the upper mass boundary. Neglecting the decay, the upper boundaries would be 174~keV (KSVZ) and 120--376~keV (DFSZ). For the KSVZ axion, which has no tree-level coupling to electrons, only the resonant reabsorption on $^{23}$Na was taken into account in the stellar opacity, corresponding to the upper coupling boundary of $1.36 \times 10^{-2}$ (Sec.~\ref{sec:coupling}).

Since the spatial distribution of the individual sources contributing to the flux is not available to us, we adopt a single effective source distance $d$. Owing to the steep $m_a^{-6}$ dependence of $L_{\text{dec}}$, the upper mass boundary is insensitive to this choice: for the KSVZ axion it varies from 1.9~keV to 1.3~keV as $d$ is increased from 1~kpc to 10~kpc. We conservatively quote the result for $d = 10$~kpc. The resulting excluded mass ranges at 90\% CL are summarized in Table~\ref{tab:mass}. Since the lower mass boundary is set by the transparent-regime signal rate, at which the decay length exceeds the size of the galaxy by many orders of magnitude, it does not depend on these assumptions.

\begin{table*}[htbp]
    \centering
    \caption{Axion masses excluded at 90\% CL for the KSVZ and DFSZ QCD axions. The upper boundaries include the two-photon decay of the axion during propagation, evaluated for an effective source distance of $d = 10$~kpc ($d = 1$~kpc in parentheses).}
    \label{tab:mass}
    \setlength{\tabcolsep}{9pt}
    \renewcommand{\arraystretch}{1.35}
    \begin{tabular}{lcc}
        \thickhline
        Model & $|g_{\text{eff}}^{^{23}\text{Na}, aNN}|/(m_a/\text{eV})$ & Excluded mass range \\
        \thickhline
        KSVZ & $7.72 \times 10^{-8}$ & 29~eV -- 1.3 (1.9)~keV \\ \hline
        DFSZ, $\sin^2\beta = 0$ & $2.84 \times 10^{-8}$ & 80~eV -- 1.7 (2.6)~keV \\ \hline
        DFSZ, $\sin^2\beta = 0.5$ & $6.63 \times 10^{-8}$ & 34~eV -- 1.8 (2.6)~keV \\ \hline
        DFSZ, $\sin^2\beta = 1$ & $1.04 \times 10^{-7}$ & 22~eV -- 1.8 (2.7)~keV \\
        \thickhline
    \end{tabular}
\end{table*}

We therefore exclude, at 90\% CL,
\begin{equation}
29~\text{eV} \lesssim m_a \lesssim 1.3~\text{keV} \quad \text{(KSVZ)},
\end{equation}
and DFSZ axions from 22--80~eV up to 1.7--1.8~keV. These masses lie above the region constrained by SN1987A cooling. Between the conservative SN1987A trapping limit of Ref.~\cite{Caputo:2024oqc} and the present lower bound, i.e., for KSVZ axions with masses of about 4--29~eV, the parameter space is not covered by this search. This region may already be excluded by the more stringent SN1987A bounds of Ref.~\cite{Lella2024} (see Sec.~\ref{sec:isospin}).

We note that QCD axions in this mass range are also subject to stellar-evolution bounds through their couplings to photons and electrons, from horizontal-branch stars~\cite{Ayala:2014pea} and red giants~\cite{Capozzi:2020cbu}, to constraints from their radiative decays~\cite{DiLuzio:2020wdo}, and to cosmological constraints on hot dark matter~\cite{DEramo2022PRL,DEramo2022JHEP,Notari2023}, which, however, depend on assumptions about the thermal history of the early universe. The present limits rely on the axion-nucleon coupling alone and are independent of these assumptions.

\begin{figure*}[htbp]
    \centering
    \includegraphics[width=0.8\textwidth]{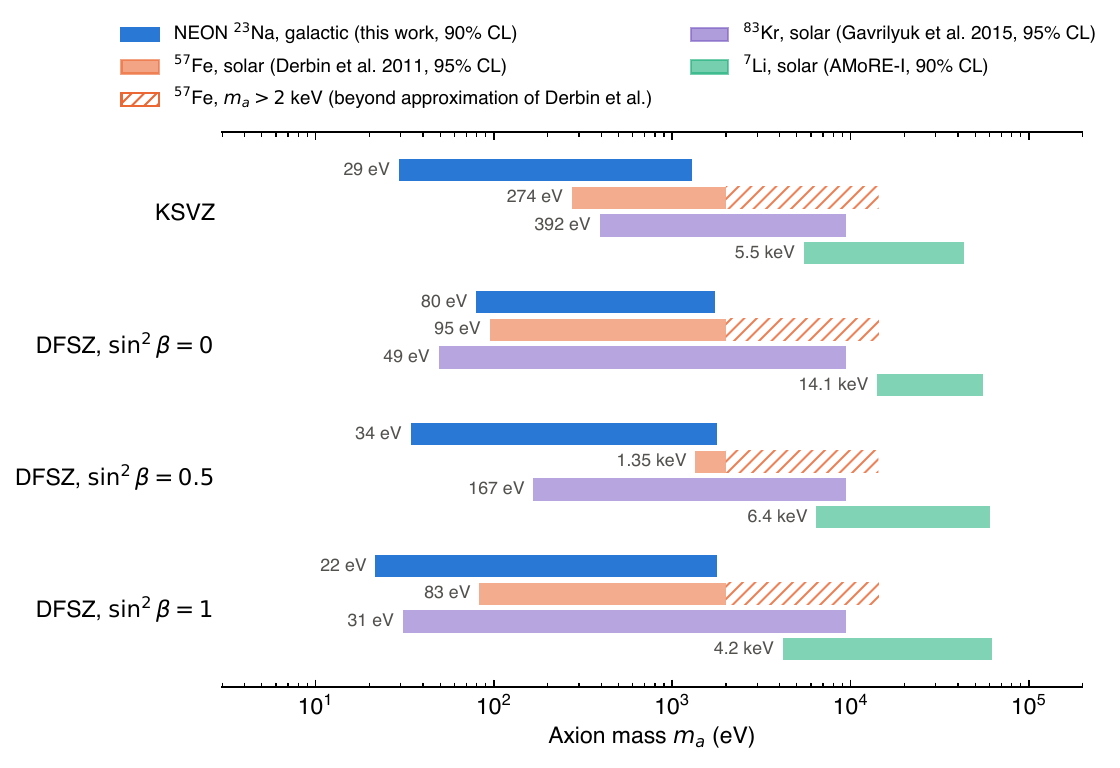}
    \caption{Axion masses excluded by this work (blue, 90\% CL) for the KSVZ and DFSZ QCD axions, compared with the solar-axion resonant-absorption searches using $^{57}$Fe~\cite{Derbin2011} (orange, 95\% CL), $^{83}$Kr~\cite{Gavrilyuk2015Kr} (purple, 95\% CL), and $^7$Li~\cite{AMoRE2026} (green, 90\% CL). All limits are evaluated with the same, modern nucleon couplings of the QCD axion~\cite{Haxton_Na23_Arxiv2,GrilliDiCortona2016}. The published solar limits, derived with older hadronic-axion couplings, were converted as described in Sec.~\ref{sec:solar}. For the solar searches, the upper edges shown are estimated in this work (Sec.~\ref{sec:solar}). The hatched region for $^{57}$Fe ($m_a > 2$~keV) lies outside the approximation $(p_a/p_\gamma)^6 \simeq 1$ used in Ref.~\cite{Derbin2011}.}
    \label{fig:comparison}
\end{figure*}

\begin{figure*}[htbp]
    \centering
    \includegraphics[width=\textwidth]{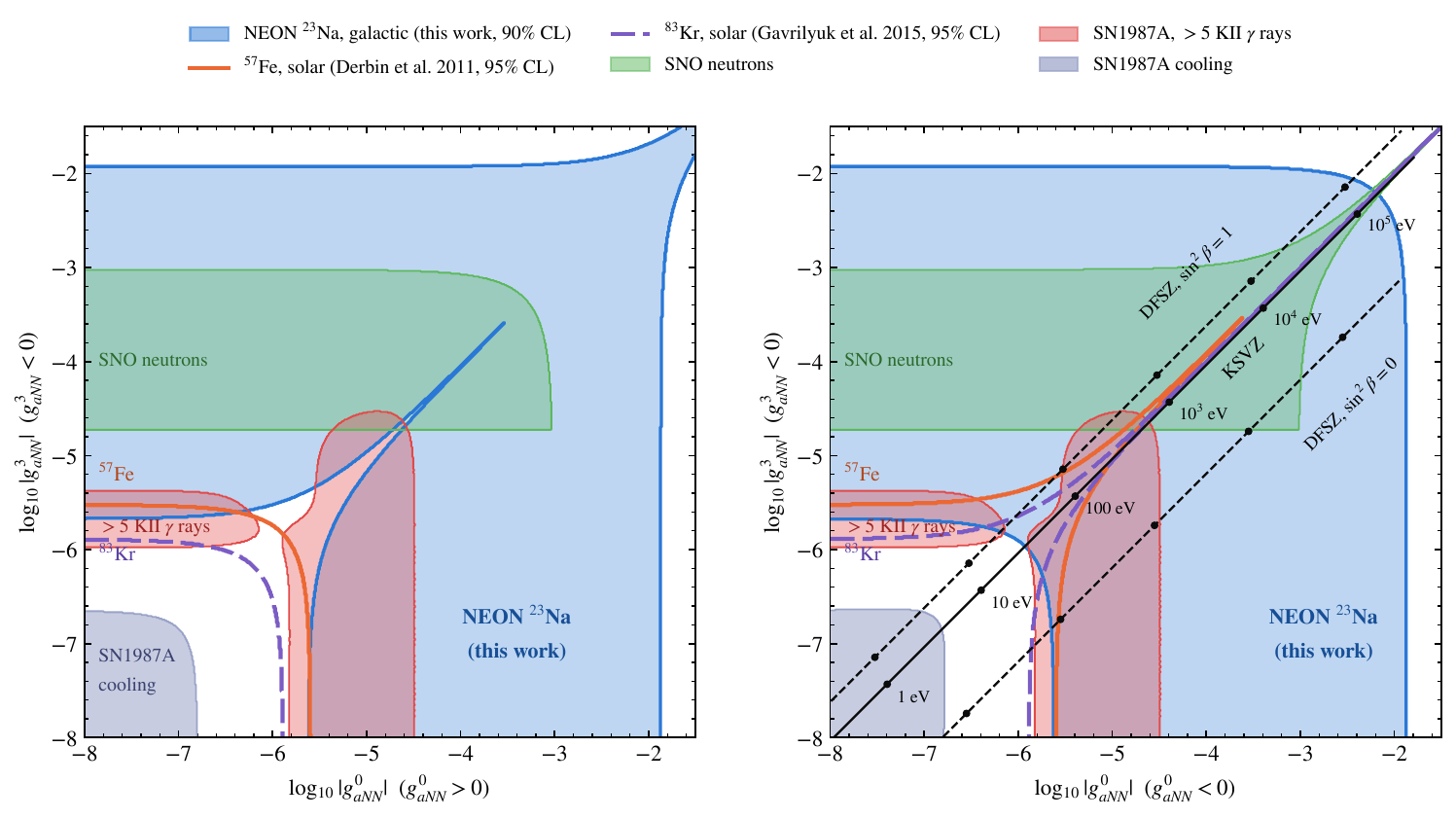}
    \caption{Region of the isoscalar and isovector axion-nucleon couplings excluded by this work (blue, 90\% CL) for (left) opposite and (right) equal signs of $g^0_{aNN}$ and $g^3_{aNN}$, in the representation of Ref.~\cite{Haxton_Na23_Arxiv2}. The upper boundary of the NEON region is due to reabsorption of the axions in the carbon-burning stars. Existing constraints are shown for comparison: SN1987A cooling~\cite{Caputo:2024oqc}, the production of neutrons in SNO by solar axions~\cite{Bhusal2021,Haxton_Na23_Arxiv2}, and more than five $\gamma$-ray events in Kamiokande-II following axion absorption on $^{16}$O~\cite{Engel1990}, as re-evaluated in Ref.~\cite{Haxton_Na23_Arxiv2}. The orange solid and purple dashed lines are the boundaries of the regions excluded by the solar $^{57}$Fe~\cite{Derbin2011} and $^{83}$Kr~\cite{Gavrilyuk2015Kr} searches (95\% CL), which lie on the side of larger couplings. The KSVZ and DFSZ ($\sin^2\beta = 0$ and 1) QCD axion trajectories are shown in the right panel, with dots marking decades in the axion mass. The blue region assumes that the axions reach Earth without decaying. For QCD axions, the two-photon decay restricts the excluded masses to the ranges given in Table~\ref{tab:mass}. The right panel is also shown in the companion Letter~\cite{NEON_Na23_PRL}.}
    \label{fig:isospin}
\end{figure*}

\section{Comparison with other constraints}
\label{sec:comparison}
\subsection{Solar-axion resonant-absorption searches}
\label{sec:solar}

Resonant absorption of monochromatic solar axions has been searched for using the 14.4~keV M1 transition of $^{57}$Fe~\cite{Krcmar1998,Namba2007,Derbin2009,Derbin2011}, the 9.4~keV M1 transition of $^{83}$Kr~\cite{Gavrilyuk2015Kr}, and the 477.6~keV M1 transition of $^7$Li~\cite{Krcmar2001,Belli2012Li7,AMoRE2026}. As in the present search, the axion is coupled to nucleons at both production and detection, so that the signal rate scales as the fourth power of a single effective coupling, and the results can be compared directly in terms of that coupling. The isospin structure of the effective coupling, however, differs between the nuclei, as seen in the excluded couplings:
\begin{itemize}
\item $^{23}$Na (this work): $|g_{app} - 0.062\,g_{ann}| > 2.26 \times 10^{-6}$ (90\% CL).
\item $^{57}$Fe: the most sensitive search excluded $|-1.19\,g^0_{aNN} + g^3_{aNN}| > 3.0 \times 10^{-6}$ (95\% CL)~\cite{Derbin2011}, which corresponds to $|g_{ann} + 0.087\,g_{app}| > 2.74 \times 10^{-6}$. The unpaired valence nucleon of $^{57}$Fe is a neutron, and the coupling is dominated by $g_{ann}$.
\item $^{83}$Kr: a search with a krypton proportional counter excluded $|g^3_{aNN} - g^0_{aNN}| > 1.29 \times 10^{-6}$ (95\% CL)~\cite{Gavrilyuk2015Kr}, i.e., $|g_{ann}| > 1.29 \times 10^{-6}$. This result was obtained with single-particle estimates of the nuclear matrix elements, for which the transition is governed by the unpaired neutron alone. A later conference report on the second stage of this experiment gives $|g_{ann}| \le 1.02 \times 10^{-6}$ (95\% CL)~\cite{Gavrilyuk2018Kr}, which would lower the $^{83}$Kr mass bounds given below by 21\%, to 310~eV for the KSVZ axion. In this case, the $^{83}$Kr bound would be the lower one for DFSZ axions with $\sin^2\beta \lesssim 0.14$ instead of 0.09. We use the result of Ref.~\cite{Gavrilyuk2015Kr} in the following.
\item $^7$Li: the most stringent limit, $m_a < 6.7$~keV (90\% CL), was recently obtained by AMoRE-I with Li$_2$MoO$_4$ cryogenic detectors~\cite{AMoRE2026}, improving on $m_a < 8.6$~keV (90\% CL) from a LiF crystal~\cite{Belli2012Li7}. Both limits were derived with the expected absorption rate of Ref.~\cite{Krcmar2001}, $R = 1.3 \times 10^{-17}\,(m_a/1~\text{eV})^4$ per gram of $^7$Li per day, which assumes that the M1 transition is governed by the proton coupling alone and adopts an older parametrization of the hadronic axion couplings, $|g_{app}| = 6.32 \times 10^{-8}\,(m_a/\text{eV})$. The mass limits thus correspond to the exclusion of $|g_{app}| > 4.24 \times 10^{-4}$ (AMoRE-I) and $|g_{app}| > 5.44 \times 10^{-4}$ (LiF).
\end{itemize}
NEON and the $^7$Li searches thus probe the same proton-dominated coupling, whereas the $^{57}$Fe and $^{83}$Kr searches probe nearly orthogonal, neutron-dominated combinations and are therefore complementary in the $(g_{app}, g_{ann})$ plane.

The published mass limits of the solar searches were obtained with older parametrizations of the hadronic axion couplings and depend strongly on them~\cite{Derbin2009}. For a consistent comparison, we have converted the coupling limits above into axion masses using the same QCD axion couplings as for NEON~\cite{Haxton_Na23_Arxiv2,GrilliDiCortona2016}. For example, the modern KSVZ couplings give $|g_{app}| = 0.47\,m_N/f_a = 7.74 \times 10^{-8}\,(m_a/\text{eV})$, 22\% larger than the value underlying the $^7$Li analyses given above. The same coupling limit, $|g_{app}| = 4.24 \times 10^{-4}$, therefore corresponds to $m_a < 5.5$~keV for the KSVZ axion rather than the published 6.7~keV. Likewise, the $^{57}$Fe coupling limit corresponds to $m_a = 274$~eV for the KSVZ axion rather than the published 145~eV~\cite{Derbin2011}, because the modern couplings give a smaller $^{57}$Fe effective coupling per unit mass, $|C_n + 0.087\,C_p|\,m_N/f_a$ with $|C_n + 0.087\,C_p| = 0.061$. The $^{83}$Kr coupling limit corresponds to $m_a = 392$~eV for the KSVZ axion rather than the published 100~eV~\cite{Gavrilyuk2015Kr}, because of the small neutron coupling, $|C_n| = 0.02$. The results are listed in Table~\ref{tab:comparison} and shown in Fig.~\ref{fig:comparison}.

The present result substantially improves upon these earlier laboratory searches. For the KSVZ axion, the lower mass boundary of 29~eV obtained here is a factor of 9 below that of the most sensitive $^{57}$Fe search~\cite{Derbin2011}, 274~eV, corresponding to an improvement by nearly four orders of magnitude in the signal rate, a factor of 13 below that of the $^{83}$Kr search~\cite{Gavrilyuk2015Kr}, 392~eV, and a factor of 190 below that of the most recent $^7$Li search, AMoRE-I~\cite{AMoRE2026}, 5.5~keV. For DFSZ axions, the lower mass bound obtained here is the most stringent for $\sin^2\beta \gtrsim 0.09$, while the $^{83}$Kr bound is lower for $\sin^2\beta \lesssim 0.09$, where the axion-neutron coupling is largest (49~eV compared with 80~eV at $\sin^2\beta = 0$). The improvement is particularly large where the neutron-dominated couplings are suppressed. The $^{57}$Fe coupling, $g_{ann} + 0.087\,g_{app}$, vanishes for DFSZ axions at $\sin^2\beta \approx 0.47$, and for the KSVZ axion it would vanish for a neutron coupling coefficient $C_n = (f_a/m_N)\,g_{ann} \approx +0.04$, which lies within $2\sigma$ of the current determination $C_n = -0.02 \pm 0.03$~\cite{GrilliDiCortona2016}. The $^{83}$Kr coupling, $g_{ann}$, vanishes for DFSZ axions at $\sin^2\beta \approx 0.39$, and for the KSVZ axion it is compatible with zero within $1\sigma$, so that the $^{83}$Kr bound for this model relies on the central value of $C_n$. For DFSZ axions with $\sin^2\beta = 0.5$, for example, the NEON lower bound of 34~eV is a factor of 40 below the $^{57}$Fe bound of 1.35~keV and a factor of 5 below the $^{83}$Kr bound of 167~eV. These factors compare our 90\% CL limits with the 95\% CL limits of Refs.~\cite{Derbin2011,Gavrilyuk2015Kr}. At 95\% CL, the NEON lower bounds become 31~eV for the KSVZ axion and 36~eV for the DFSZ axion with $\sin^2\beta = 0.5$, so that the factors of 9 and 40 are essentially unchanged (9 and 38). Compared with the published $^{57}$Fe bound of 145~eV, the improvement for the KSVZ axion is a factor of 5. In contrast, the $^{23}$Na coupling, $g_{app} - 0.062\,g_{ann} = (m_N/f_a)(C_p - 0.062\,C_n)$, is dominated by the proton coupling: $|C_p - 0.062\,C_n|$ ranges from 0.2 (DFSZ, $\sin^2\beta = 0$) to 0.6 (DFSZ, $\sin^2\beta = 1$), with 0.5 for the KSVZ axion, and cannot be suppressed by such cancellations.

We note that the solar flux is determined by the standard solar model, while the galactic $^{23}$Na flux relies on a model of the galactic population of carbon-burning stars, whose statistical uncertainty has been included in the present limit. The solar searches reported only the lower edge of the excluded mass region. Their upper edges are set by two effects. First, the axion mass cannot exceed the transition energy, and the emission and absorption rates are suppressed by $(q_a/\epsilon_a)^4$ close to this kinematic limit. Second, as for the galactic $^{23}$Na axions, the axions can decay into two photons on their way to the detector, here over the Sun-Earth distance of 1~AU. Applying the same treatment as for NEON, with the signal rate scaling as $m_a^4 (q_a/\epsilon_a)^4 \exp(-1\,\text{AU}/L_{\text{dec}})$ relative to the published lower edge, we estimate the upper edges listed in Table~\ref{tab:comparison}. For $^{57}$Fe, the decay length exceeds 1~AU by many orders of magnitude, and the excluded region extends essentially to the kinematic limit of 14.4~keV. However, the analysis of Ref.~\cite{Derbin2011} assumed $(p_a/p_\gamma)^6 \simeq 1$, which holds only for $m_a \lesssim 2$~keV, so the region above 2~keV would require a dedicated re-evaluation. For $^{83}$Kr, the excluded region likewise extends essentially to the kinematic limit of 9.4~keV. For $^7$Li, the decay over 1~AU limits the excluded region to below 44--62~keV, well below the kinematic limit of 477.6~keV. Reabsorption of the axions in the solar interior, which would become relevant only at larger couplings, was not considered. The much lower upper edge for NEON, 1.3--1.8~keV, reflects the kpc distances to the galactic sources, since $L_{\text{dec}} \propto m_a^{-6}$.

In the plane of the isoscalar and isovector couplings used in Fig.~\ref{fig:isospin}, the $^{57}$Fe limit (orange line), which excludes $|-1.19\,g^0_{aNN} + g^3_{aNN}| > 3.0 \times 10^{-6}$, leaves an allowed region of similar size to that of NEON, but the two searches lose sensitivity along different directions: the $^{23}$Na coupling vanishes for $g^3_{aNN} \approx -0.88\,g^0_{aNN}$, i.e., along the narrow allowed wedge in the left panel of Fig.~\ref{fig:isospin}, which is covered by $^{57}$Fe, whereas the $^{57}$Fe coupling vanishes for $g^3_{aNN} \approx 1.19\,g^0_{aNN}$, in the right panel, a direction that the KSVZ trajectory can approach within the uncertainty of $C_n$ and that is covered by NEON. The $^{83}$Kr limit (purple dashed line), $|g^0_{aNN} - g^3_{aNN}| \le 1.29 \times 10^{-6}$, is more stringent than the present result where the axion-neutron coupling is sizable, in particular for couplings of opposite sign (left panel), and also covers the wedge left by NEON. It loses sensitivity along $g^3_{aNN} = g^0_{aNN}$ in the right panel, i.e., for a vanishing neutron coupling, close to the KSVZ trajectory, a region that is covered by NEON. The boundary of the $^7$Li exclusion, $|g^0_{aNN} + g^3_{aNN}| = 4.24 \times 10^{-4}$, is not shown. It lies well inside the region excluded by NEON, which thus covers the couplings excluded by the $^7$Li searches up to the stellar reabsorption limit. For QCD axions, however, the two-photon decay ends the NEON exclusion at 1.3--1.8~keV, so that the higher masses excluded by the $^7$Li searches (Table~\ref{tab:comparison}) are not reached by NEON.

Searches using solar axions with other couplings, such as CAST~\cite{CAST2009Fe57}, CUORE~\cite{CUORE2013Fe57}, XENON1T~\cite{XENON1T2020ER}, and Borexino~\cite{Bellini2008,Borexino2012pd}, constrain products of the axion-nucleon coupling with the axion-photon or axion-electron couplings and are not included in this comparison.

\begin{table*}[htbp]
    \centering
    \caption{Axion mass regions excluded by resonant-absorption searches for nucleon-coupled stellar axions, evaluated with the same QCD axion couplings~\cite{Haxton_Na23_Arxiv2,GrilliDiCortona2016}. The upper edges of the solar searches are estimated in this work (see text). For $^{57}$Fe, the region above 2~keV lies outside the approximation used in Ref.~\cite{Derbin2011}. The $^{57}$Fe and $^{83}$Kr limits are at 95\% CL, and the others at 90\% CL. For NEON, see also Table~\ref{tab:mass}.}
    \label{tab:comparison}
    \setlength{\tabcolsep}{6pt}
    \renewcommand{\arraystretch}{1.35}
    \begin{tabular}{lcccc}
        \thickhline
        Model & NEON $^{23}$Na & $^{57}$Fe~\cite{Derbin2011} & $^{83}$Kr~\cite{Gavrilyuk2015Kr} & $^7$Li~\cite{AMoRE2026} \\
        \thickhline
        KSVZ & 29~eV -- 1.3~keV & 274~eV -- 14.4~keV & 392~eV -- 9.4~keV & 5.5 -- 44~keV \\ \hline
        DFSZ, $\sin^2\beta = 0$ & 80~eV -- 1.7~keV & 95~eV -- 14.4~keV & 49~eV -- 9.4~keV & 14.1 -- 56~keV \\ \hline
        DFSZ, $\sin^2\beta = 0.5$ & 34~eV -- 1.8~keV & 1.35 -- 14.3~keV & 167~eV -- 9.4~keV & 6.4 -- 60~keV \\ \hline
        DFSZ, $\sin^2\beta = 1$ & 22~eV -- 1.8~keV & 83~eV -- 14.4~keV & 31~eV -- 9.4~keV & 4.2 -- 62~keV \\
        \thickhline
    \end{tabular}
\end{table*}

\subsection{Isospin structure and astrophysical constraints}
\label{sec:isospin}

Figure~\ref{fig:isospin} shows the present result, without assuming a relation between the nucleon couplings and the axion-photon coupling, in the plane of the isoscalar and isovector couplings, $g^0_{aNN}$ and $g^3_{aNN}$ [Eq.~(\ref{eq:lagrangian})], in which the effective coupling reads $g_{\text{eff}}^{^{23}\text{Na}, aNN} \propto 0.884\,g^0_{aNN} + g^3_{aNN}$ [Eq.~(\ref{eq:geff})]. Because the $^{23}$Na transition is governed by the unpaired proton, NEON excludes nearly the entire plane above $|g^{0,3}_{aNN}| \sim 2 \times 10^{-6}$, up to the stellar reabsorption limit at $\sim 10^{-2}$, leaving only a narrow wedge along the direction $g^3_{aNN} \approx -0.88\,g^0_{aNN}$, where the $^{23}$Na effective coupling vanishes. The excluded region encompasses most of the parameter space constrained by SNO and by the Kamiokande-II $\gamma$-ray events from SN1987A, and extends down to the vicinity of the SN1987A cooling bound. Like the present search, the SNO bound combines a stellar axion source with a terrestrial detector, but it relies on solar axions absorbed by deuterons, constrains only the isovector coupling, and starts at couplings an order of magnitude larger. The present result thus provides the first laboratory constraint on the axion-proton coupling at the $10^{-6}$ level.

The SN1987A constraints in this regime are currently under debate. Including pion-induced processes in the core, Ref.~\cite{Lella2024} extended the cooling bound to $|g_{app}| \approx 2.5 \times 10^{-6}$, for a coupling to protons only ($g_{ann} = 0$), and argued that the absence of an axion-induced signal in Kamiokande-II excludes larger couplings. Reference~\cite{Haxton_Na23_Arxiv2} pointed out that the more energetic axions responsible for these bounds are efficiently absorbed by $\alpha$ particles and iron-group nuclei outside the axiosphere, which considerably weakens them, and adopted the conservative cooling bound of Ref.~\cite{Caputo:2024oqc} shown in Fig.~\ref{fig:isospin}. For $g_{ann} = 0$, $g_{\text{eff}}^{^{23}\text{Na}, aNN} = g_{app}$, so that with the cooling bound of Ref.~\cite{Lella2024} the upper boundary of the SN1987A cooling region would slightly overlap the lower boundary of the present exclusion, $|g_{\text{eff}}^{^{23}\text{Na}, aNN}| = 2.26 \times 10^{-6}$. In either case, the present result is independent of supernova modeling.

\section{Discussion and outlook}
\label{sec:discussion}
The limit derived from the NEON experiment provides the most stringent laboratory constraint on the axion-proton coupling from resonant absorption of stellar axions, improving on the solar $^7$Li search~\cite{AMoRE2026} by more than two orders of magnitude in the coupling and complementing the neutron-dominated $^{57}$Fe and $^{83}$Kr searches~\cite{Derbin2011,Gavrilyuk2015Kr}. For the KSVZ axion, it lowers the lower mass bound of laboratory searches for nucleon-coupled stellar axions from 274~eV to 29~eV, and for DFSZ axions it gives the most stringent bound, 22--64~eV, for $\sin^2\beta \gtrsim 0.09$, deep into the $m_a \gtrsim 10$~eV region previously constrained mainly by SN1987A. Unlike the SN1987A bounds in this regime, our constraint is independent of supernova modeling. It relies on a laboratory measurement and on a continuous galactic flux from the hydrostatic carbon-burning phase of hundreds of massive stars, whose statistical uncertainty has been included in the analysis. 

Our result also demonstrates that existing NaI(Tl) dark matter detector arrays can be used to search for nucleon-coupled axions at energies of hundreds of keV, in parallel with their low-energy programs. Because the signal rate scales as the fourth power of the coupling, the coupling limit improves only as the eighth root of the ratio of exposure to background, so that a substantial improvement requires both a much larger exposure and a lower background. Combined data from current and future NaI(Tl) arrays, such as COSINE-100~\cite{COSINE-100:2024nfa}, COSINE-100U~\cite{COSINE-100U:2025}, COSINE-200~\cite{COSINE:2020egt}, and ANAIS-112~\cite{Amare:2025dfq}, may extend the search further toward the SN1987A trapping limit.

\section*{Data availability}
All data and materials used in this analysis are presented in the paper. Additional data are available from the corresponding author upon reasonable request.

\begin{acknowledgments}
We thank the Korea Hydro and Nuclear Power (KHNP) company for the help and support provided by the staff members of the Safety and Engineering Support Team of Hanbit Nuclear Power Plant 3 and the IBS Research Solution Center (RSC) for providing high performance computing resources. 
This work is supported by the Institute for Basic Science (IBS) under Project Code IBS-R016-A1 and the National Research Foundation (NRF) grant funded by the Korean government (MSIT) (NRF-2021R1A2C1013761, NRF-2021R1A2C3010989, and RS-2026-25587387), Republic of Korea. The work of KJB is supported by the NRF with Grant Nos.~RS-2022-NR070836 and RS-2025-24523746. The work of SS is supported by the IBS under Project Code IBS-R018-D1 and by the NRF with Grant No.~RS-2025-00562917. The work of SY is supported by the Basic Science Research Program through the NRF funded by the Ministry of Education (No.~RS-2026-25571203).
\end{acknowledgments}

\end{document}